\pdfoutput=1
\documentclass[11pt]{article}
\usepackage[T1]{fontenc}
\usepackage[margin=1in]{geometry}
\usepackage{newtxtext,newtxmath}
\usepackage{microtype}
\usepackage{amsmath}
\usepackage{booktabs,tabularx}
\usepackage{enumitem}
\usepackage{graphicx}
\usepackage{xcolor}
\usepackage[numbers,sort&compress]{natbib}
\definecolor{citered}{HTML}{B0473C}
\definecolor{refgreen}{HTML}{4F7A2A}
\definecolor{urlnavy}{HTML}{36425F}
\usepackage[colorlinks,citecolor=citered,linkcolor=refgreen,urlcolor=urlnavy]{hyperref}
\usepackage[capitalise]{cleveref}
\crefname{figure}{Fig.}{Figs.}
\Crefname{figure}{Fig.}{Figs.}
\crefname{table}{Table}{Tables}
\crefname{section}{Section}{Sections}
\crefname{appendix}{Appendix}{Appendices}
\makeatletter
\g@addto@macro\appendix{%
  \crefalias{section}{appendix}%
  \crefalias{subsection}{appendix}%
}
\makeatother

\graphicspath{{figures/}}
\hypersetup{
  pdftitle={The Rank-Provenance Gap: Silent Remapping and Its Cost in Distributed LLM Training},
  pdfauthor={Weicheng Xue},
  pdfsubject={Rank assignment and performance measurement in distributed training},
  pdfkeywords={rank assignment, distributed training, collective communication, topology-aware mapping, rendezvous, performance measurement}
}

\newcommand{\code}[1]{\texttt{#1}}
\newcommand{\runin}[1]{\par\noindent\textbf{#1}\enspace\ignorespaces}
\newcommand{\sys}{\textsc{RankGuard}}
\newcolumntype{Y}{>{\raggedright\arraybackslash}X}

\title{The Rank-Provenance Gap: Silent Remapping and Its Cost\\
in Distributed LLM Training}
\author{Weicheng Xue}
\date{\small Technical report, version of 2 December 2026}

\begin{document}
\maketitle

\begin{abstract}
Topology-aware placement assumes that each worker receives the rank the
operator intended. In practice the final rank comes from whichever layer
of the launch stack assigns it last, and that layer can replace an
explicit placement while the launch still succeeds. This technical
report is a measurement study of that rank-provenance gap. It combines a
source audit of 16 rank-producing launch paths, controlled launches, and
fixed-allocation timing on two accelerator platforms; it reports no new
placement algorithm. On a four-node A800 allocation, the PyTorch 2.11
\code{torchrun} \code{c10d} backend replaced all four explicitly
requested node ranks with their positions in a name-sorted participant
list and exited normally, with no diagnostic; the documentation ties
the option to the \code{static} backend, which delivered the ranks
unchanged, and later releases warn. In an Ascend 910C post-training stack, the verl Ray controller
numbered workers by sorting host IP addresses as text. On a 128-die,
two-chassis allocation with the node set and weight-refit configuration
fixed, a chassis-contiguous order reduced steady-state step time from
178.65 to 156.70 seconds (12.3\%) relative to this historical default. A
uniform order with the same number of chassis crossings as the default
was 17.46 seconds per step faster than the default, so the crossing count
alone does not determine the cost. On three further chassis pairs, fully
interleaving the ranks lowered large-message AllGather bandwidth from
97.9--100.5 to 47.5--54.8 GB/s. Within one chassis, tested reorderings
changed actor-update time by less than 2\%, and differences between
selected A800/InfiniBand orders were comparable to repeat variation. A
startup check that compares the delivered worker map with a declared
host manifest lets operators find such a mismatch before attributing a
slowdown to the network or changing the placement.
\end{abstract}


\section{Introduction}
\label{sec:intro}

Large training jobs map a logical rank space onto physical hosts.
Data-parallel, tensor-parallel and pipeline groups are built from rank
numbers, so the rank-to-host map decides which groups cross slow links.
Placement algorithms and topology-aware schedulers therefore choose a
layout before launch~\cite{agarwal,hoefler,treematch,megatron,arnold,ncclx}.
All of them assume that the chosen layout is the one the workers
eventually use. This report tests that assumption at the launch boundary.

\begin{figure}[tbp]
  \centering
  \includegraphics[width=\linewidth]{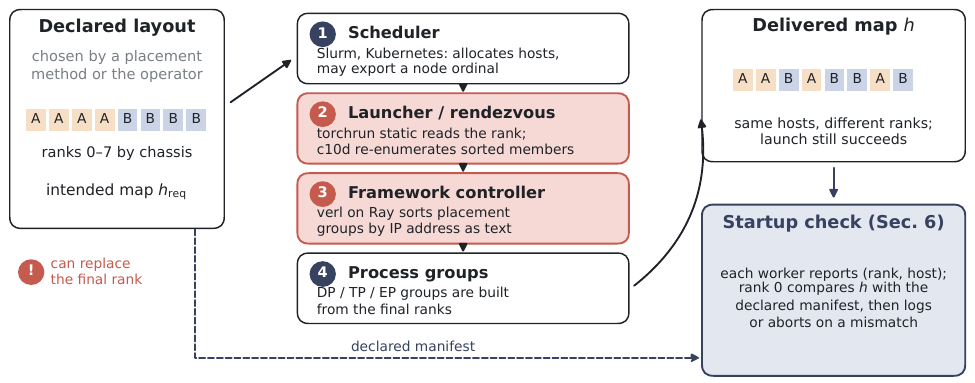}
  \caption{Where the rank map can change. Several layers can assign the
  final rank; two of the audited layers (red) can replace a declared
  layout without failing the launch. The strips are schematic, not
  measured orders. The startup check of \cref{sec:diagnosis} compares
  the delivered map with the declared manifest.}
  \label{fig:overview}
\end{figure}

\runin{Observation.} During a four-node launch on a commercial GPU
cluster, every worker reported a valid rank and the launcher exited
normally. Yet with the \code{c10d} backend, \emph{none} of the workers
received the node rank supplied by the caller. Repeating the deliberately
reversed request with \code{static} delivered all four ranks on the same
hosts. Membership checks and a successful exit hid a disagreement that
only the worker environment exposed (\cref{fig:overwrite}). The PyTorch
documentation does tie \code{-{}-node-rank} to \code{static}~\cite{torchrunmain};
the problem is that, in the measured release, nothing rejected or flagged
the explicit value under \code{c10d}. Releases from 2.13 log a warning
instead~\cite{torchwarn}.

\runin{Why it matters.} A different producer made the disagreement
expensive. In the measured Ascend GRPO training stack, the historical
verl controller numbered workers after sorting host IP addresses as text.
On the primary 128-die comparison, this default ran at 178.65 seconds per
step, against 156.70 with the same hosts numbered contiguously by chassis
and the same bucketed weight refit. The A800 probe identifies \emph{who}
assigns the rank; the Ascend comparison prices candidate orders in a real
training workload. Inputs on which a naming rule matters do appear in
practice: 28 of 220 public host lists order differently under lexical and
numeric sorting. This count describes inputs, not how often a production job
receives a harmful permutation (\cref{app:survey}).

\runin{What is already known.} That rank order can change collective
performance on a fixed allocation is established for tiered
networks~\cite{rubik,cloudcollectives}, and at least one production
training scheduler already assigns consecutive ranks to nearby hosts for
that reason~\cite{ncclx}.
The \code{torchrun} documentation also states which backend reads
\code{-{}-node-rank}~\cite{torchrunmain}. This report does not claim
these facts as new. What it adds is a record of \emph{where} the final
rank is assigned in common launch paths, a measured price for one
realistic permutation on a fixed allocation, and a check that tells an
operator whether the intended map arrived.

\runin{This report.} A scheduler can bind a pod to its intended host
without binding a downstream rendezvous to the pod's ordinal. We call the
possible disagreement between the intended and the delivered rank map a
\textbf{\emph{rank-provenance gap}} (\cref{fig:overview}). Fixing one
sorting key removes a naming artifact but does not close the gap for an
explicitly chosen layout. The report makes four contributions:
\begin{itemize}
\item We trace the final rank producer in 16 launch paths across
  PyTorch, training frameworks, Slurm and Kubernetes operators, and
  verify the delivered order in controlled launches
  (\cref{sec:provenance}).
\item We measure the cost of the historical verl order on a fixed
  128-die allocation, separating rank ordering from weight refit, and
  show that an order with the default's crossing count is still
  substantially faster than the default (\cref{sec:method,sec:results}).
\item We bound the result with single-chassis, A800/NCCL and HCCL
  collective controls, and with matched whole-job timing and validation
  scores (\cref{sec:results}).
\item We describe a startup check that compares the delivered worker
  map with a declared manifest, and show why such a check must match
  the process groups that matter (\cref{sec:diagnosis}).
\end{itemize}
\Cref{tab:glance} lists each finding with the evidence behind it and the
limit that matters most for reading it.

\begin{table}[tbp]
\centering
\small
\caption{Findings at a glance. ``Evidence'' gives the size and unit of
the supporting data; ``Main limit'' is the restriction a reader should
apply first. \Cref{sec:validity} collects all threats to validity.}
\label{tab:glance}
\begin{tabularx}{\linewidth}{@{}>{\raggedright\arraybackslash}p{.27\linewidth}YYl@{}}
\toprule
Finding & Evidence & Main limit & Where \\
\midrule
Switching the \code{torchrun} backend to \code{c10d} replaces explicit node ranks; the measured release gave no diagnostic
& Source audit; one production trace on four A800 hosts; CPU desk tests
& Documented behaviour; releases from 2.13 warn; one production allocation
& \cref{sec:backend} \\
The verl controller can reorder hosts by sorting IP text
& Source audit of one verl snapshot; realized orders in training runs
& One framework version; upstream fix open at the recorded check
& \cref{sec:framework} \\
The historical verl order costs 12.3\% per step
& Pair II: archived means of steps 3--6 per arm, 128 dies; Pair I (12.7\%) annotated
& Two chassis pairs; default arm lacks the override code path
& \cref{sec:crossing} \\
Equal crossing counts can differ by 17.46\,s per step
& Uniform versus default at \(f=4/16\) on both pairs
& Mechanism not identified
& \cref{sec:crossing} \\
Without a physical boundary, reordering changes time by about 2\% or less
& One Ascend chassis, two rounds; A800 NCCL and FSDP probes
& Different workloads; does not show the fabric is flat
& \cref{sec:boundaries} \\
Large-message AllGather bandwidth roughly halves when ranks are fully interleaved
& HCCL microbenchmark on three further chassis pairs
& Changes crossing count; not a training speedup
& \cref{sec:collectives} \\
Ordering and refit are separate savings
& \(2\times2\) factorial; matched 58-step jobs for the joint change
& Joint change in whole jobs; inclusion-sensitive sizes
& \cref{sec:factorial} \\
A startup check detects a delivered-map mismatch
& Constructed Gloo cases at 16 and 128 ranks
& Not a fleet detection rate; host blocks only
& \cref{sec:diagnosis} \\
\bottomrule
\end{tabularx}
\end{table}

\runin{Scope.} The report does not propose a placement algorithm,
estimate how often production jobs receive a harmful permutation, or
compare recovery runtimes. Its timing evidence comes from one main
post-training stack on selected two-chassis allocations, and all
measurements come from archived runs whose units are listed in
\cref{app:artifact}. The startup check confirms or rejects a declared map;
it does not choose a fast one or predict a speedup when the requested
mapping is already in use.

\runin{Organization.} \Cref{sec:related} positions the study.
\Cref{sec:provenance} traces where the map changes and
\cref{sec:method} describes the measurement design.
\Cref{sec:results} prices the remapping, \cref{sec:diagnosis} describes
the startup check and recommendations, and \cref{sec:validity} collects
threats to validity. Rank retention across membership changes is
treated in \cref{app:elastic}.

\section{Related work}
\label{sec:related}

\runin{Process mapping.} Mapping processes onto a network topology is a long-standing HPC problem.
Agarwal et al.\ map tasks to reduce contention on large parallel
machines~\cite{agarwal}; Hoefler and Snir give generic strategies for
mapping communication graphs to large-scale architectures~\cite{hoefler};
TreeMatch places processes on hierarchical multicore
clusters~\cite{treematch}. Rubik and Cloud Collectives show that
changing ranks on a fixed allocation can change collective
performance~\cite{rubik,cloudcollectives}. These methods compute a
mapping. Our first observation concerns a later step: whether the
computed mapping survives the launcher that assigns the final ranks.

\runin{Placement in large-model training.} Megatron-LM composes tensor, pipeline and data parallelism and keeps
tensor-parallel groups within a server~\cite{megatron}. Arnold balances
the spread of data-parallel and pipeline groups while choosing an
allocation and modifies Megatron to realize that placement~\cite{arnold}.
MegaScale reports network tuning and in-depth observability for training
on more than 10,000 GPUs~\cite{megascale}. NCCLX relies on a
topology-aware job scheduler that assigns consecutive ranks to hosts that
are close in network distance, so that the collective library can exploit
the network structure~\cite{ncclx}. PRISM models run-time variability in
training on up to 64K GPUs and uses the model to recommend
variability-aware configurations~\cite{prism}. TACCL synthesizes collective
algorithms for a profiled topology~\cite{taccl}. These approaches differ
in which component controls locality (\cref{tab:comparators}). In the
descriptions we examined, the rank map that workers receive is assumed
to match the chosen layout rather than checked at startup.

\runin{Replacement and resilience.} Hori et al.\ measured post-replacement mapping effects for MPI stencil
patterns on real supercomputers~\cite{hori}. DLRover and NVIDIA's NVRx
implement policies for replacement order and rank
retention~\cite{dlrover,nvrx}. Oobleck re-instantiates pipeline templates
after failures~\cite{oobleck}, and TrainMover additionally moves training
state and reconfigures collectives~\cite{trainmover}. A runtime comparison
would hold the allocation, failure event and spare budget fixed, then
measure time to equivalent training progress. The evidence here does not
include that comparison.

\runin{Position of this report.} The schedulers above choose a layout
and rely on the launch stack to deliver it. This report sits one step
later: it asks which layer assigns the final rank, whether the chosen
layout survived, and what one realistic permutation costs on a fixed
allocation. Its equal-crossing comparison shows that one adjacency metric
does not predict that cost. The report adds no placement method, and the
sensitivity of collectives to rank order is prior
knowledge~\cite{rubik,cloudcollectives}. The startup check in
\cref{sec:diagnosis} addresses the step that, in the descriptions we
examined, these systems leave implicit.

\begin{table}[tbp]
\centering
\small
\caption{Comparators by decision layer. The measured ordering contrasts
hold the allocation fixed; off-line policy comparisons concern
assignments rather than elapsed training time.}
\label{tab:comparators}
\begin{tabularx}{\linewidth}{@{}>{\raggedright\arraybackslash}p{.20\linewidth}YY@{}}
\toprule
Decision & Comparator or prior mechanism & Evidence used here \\
\midrule
Launch order & Historical verl default; blocked, uniform and interleaved orders; upstream sort changes
& Fixed-host timing and assignment traces. The corrected comparator is a source-level check, not a timed current-stack baseline. \\
Placement or collective plan & Process-mapping methods; Arnold's scheduler and Megatron integration; TACCL's synthesis
& Method comparisons only. The primary comparison does not substitute nodes or change the library; internal collective plans were not observed. \\
Replacement order & NVRx FillGaps and Tree; DLRover topology sorter
& Recorded source-policy outputs on the same fixture inputs (\cref{app:elastic}), without either full runtime. \\
Recovery and training continuity & Hori et al.'s MPI mapping after replacement; Oobleck; TrainMover
& Related scope. No measurement of recovery to equivalent training progress. \\
\bottomrule
\end{tabularx}
\end{table}

\section{Where the mapping changes}
\label{sec:provenance}

\subsection{Allocation, ordering, and group construction}

Let \(H\) be the allocated host set and let \(h(r)\in H\) be the host of
worker rank \(r\) as seen after launch. A scheduler assigns resources and
may export a node ordinal. A launcher or rendezvous assigns an agent rank;
the worker launcher expands agent ranks to worker ranks. Finally, the
framework constructs process groups from worker ranks. With one agent per
host, \(k\) workers per agent, and homogeneous worker sizes, the
\code{torchrun} fast assignment path gives global ranks \(ki\) through
\(ki+k-1\) to agent rank \(i\)~\cite{pytorchdist,torchaudit}. This report uses
\emph{node rank} for the agent ordinal in one-agent-per-host launches and
states explicitly when a measurement uses worker ranks instead.

The input describes an intended mapping \(h_{\mathrm{req}}\) only if it
specifies how ordinal and host are bound: \textbf{membership and rank are
different inputs}. An unordered set \(H\), or a set plus one ordinal per host that the
consumer never reads, has no ordering semantics for that consumer. A layer
can therefore preserve every host while replacing \(h_{\mathrm{req}}\) with
its own effective map \(h\). A rank count, a unique rank on every worker,
and successful initialization are all compatible with that substitution.

\subsection{A backend switch changes the final rank producer}
\label{sec:backend}

\runin{Observation \#1: Switching the backend replaces explicit ranks.}
In the audited PyTorch source, \code{run.py} parses \code{-{}-node-rank} but
copies it into the rendezvous configuration only for \code{static}. The
static handler reads that integer. The dynamic handler used by \code{c10d}
instead enumerates the completed participant set after sorting node
descriptors. On the historical versions in this study the primary sort key
is the advertised address as text, with other descriptor fields breaking
ties. This happens when the rendezvous forms a group, before the agent
assigns worker ranks. \code{etcd-v2} selects the same dynamic handler through
a different store; legacy \code{etcd} does not~\cite{torchaudit}.
The \code{torchrun} documentation states that \code{static} uses
\code{-{}-node-rank}~\cite{torchrunmain} and that ranks may change between
restarts~\cite{torchdocs}. The replacement is therefore documented
behaviour, not a hidden defect. What was missing in the measured versions
was enforcement: under \code{c10d} the audited source and the production
release (2.11.0) accepted an explicit \code{-{}-node-rank}, discarded it,
and completed the launch without a diagnostic. An upstream change merged
in May 2026 and first released in PyTorch 2.13 now logs a warning when a
non-zero \code{-{}-node-rank} is passed to a non-\code{static}
backend~\cite{torchwarn}. The warning reports the discard; the requested
rank is still not applied.

\begin{figure}[tbp]
  \centering
  \includegraphics[width=\linewidth]{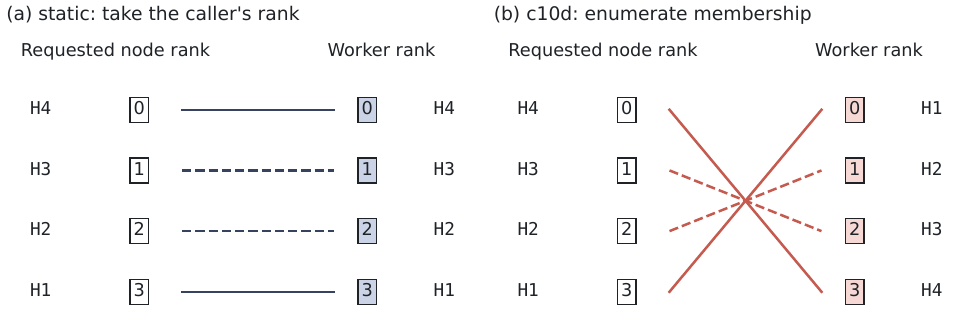}
  \caption{Same four hosts and the same requested ranks on a production
  allocation, one worker per host. Hosts are relabelled in allocation
  order. Only the rendezvous backend changes. With \code{static} the
  explicit node rank reaches the worker; with the audited \code{c10d}
  path, the worker receives its position in the name-sorted participant
  set. Values are taken from the recorded worker environment.}
  \label{fig:overwrite}
\end{figure}

\runin{Production trace.} \Cref{fig:overwrite} shows the outcome on four
A800 nodes in a Slurm~\cite{slurm} allocation (PyTorch \code{2.11.0+cu130}). Each agent requested the reverse
of allocation order in both runs. The endpoint was reachable and hosted
by the requested rank-zero host. \code{static} returned all four requests
unchanged. \code{c10d} returned all four in name order; the launcher exited
successfully and the transcript reported no rank-replacement diagnostic.
Passing \code{SLURM\_NODEID} explicitly was also tested. It happened to
match the resulting order on that allocation, which explains why testing
only identity requests would miss the distinction.

\runin{Controlled reproduction.} The production names had fixed-width
numeric fields, so mixed-width naming is not a prerequisite for replacing
an explicit rank. Separately, on a CPU wheel with a file-backed test store, synthetic names
made it possible to check the sort itself and to hold membership constant
while changing the explicit input. Switching only the backend variable
sent the same Kubeflow-style environment down the other assignment path
(\cref{app:paths}). The CPU runs exercised real agents but not a live
Kubernetes~\cite{kubernetes} controller. The production run tested the backend switch
without that store substitution.

\subsection{A framework can change the order without \code{torchrun}}
\label{sec:framework}

\runin{Observation \#2: The framework controller can reorder hosts.}
The Ascend training measurements exercise a different producer. In the
audited verl path on Ray~\cite{ray}, the controller looks up the host IP of each
placement group, sorts the groups by the string value of that IP, and
then assigns worker ranks in the resulting order~\cite{verlsource}.
The placement groups remain on the same nodes. With last octets
\code{2}--\code{9} on one chassis and \code{66}--\code{73} on another,
the historical sort places \code{7} between \code{69} and \code{70}.
It puts both of that host's neighbours in the other chassis in the
host-order cycle. The training timing results below price this verl
ordering and its alternatives; they do not attribute those times to the
PyTorch rendezvous experiment.

\runin{Takeaway.} The two paths need independent checks. A name-derived
order may differ from a numeric one, and natural sorting can correct that
difference. But a launcher that generates its own ranks may also discard
a caller's non-default order, and \textbf{natural sorting does not give
the caller authority over the resulting mapping}. A downstream MPI launch on the A800 site also delivered
the allocation's sorted order under one tested mapping option even though a
non-sorted order had been requested. Explicit rankfile and sequential
mapping controls did preserve the request. This observation is about that
installed launcher and command, not MPI's default behaviour in general.

\subsection{Scope of the source audit}

The historical audit covers 16 rank-producing paths in PyTorch, training
frameworks, Slurm and Kubernetes operators. It includes seven mechanisms:
four string-order paths, four integer-index paths, two explicit-environment
paths, two list-order paths, two discovery-order paths, one natural-order
path and one topology-order path. Three string-order paths reach the same
PyTorch producer. These counts describe the selected source versions and
branches, not the incidence of defects in deployments. The path table and
version anchors are in \cref{app:paths}. A path may preserve a hostfile
or derive a correct pod index without making any claim about where the
indexed rank eventually lands.

\section{Measurement design}
\label{sec:method}

Pricing a remapping on a real training stack raises three challenges,
which shape the design below.

\runin{Challenge \#1: Observing the delivered map.} An input host list
need not survive launch (\cref{sec:provenance}). We therefore read the
realized order from each run and keep the physical host set fixed within
a comparison (\cref{sec:exposure}).

\runin{Challenge \#2: Separating order from geometry.} Two orders can
differ both in how many chassis crossings they contain and in where those
crossings fall. A uniform order with the default's crossing count
separates the two (\cref{sec:contrast-design}).

\runin{Challenge \#3: Separating order from refit and noise.} Weight refit
changes communication independently of rank order, and a shared cluster
adds run-to-run variation. We fix refit within each primary comparison,
vary it in a separate factorial, and add a single-chassis control
(\cref{sec:units,sec:contrast-design}).

\subsection{Mapping and exposure}
\label{sec:exposure}

With \(m\) hosts, let \(s_i\) denote
the \(i\)-th host in the observed node-rank order and \(d(s_i)\) its
physical chassis. We count crossings of the circular host order,
including the edge from last to first:
\[
  f(s)=\frac{1}{m}\sum_{i=0}^{m-1}
       \mathbf{1}\{d(s_i)\ne d(s_{(i+1)\bmod m})\}.
\]
This counts host adjacencies. It neither counts all worker-level network
transfers nor reconstructs a collective library's channels or routes.
We also record whether a host has both neighbours on another chassis.
The latter distinguishes orderings that have identical \(f\) but put
crossings in different positions. Neither descriptor includes the bytes
transferred by a process group. \Cref{tab:terms} fixes the terms and
the host orders used in the rest of the report.

\begin{table}[tbp]
\centering
\small
\caption{Terms and host orders. Patterns give the chassis (A or B) of
node ranks 0--15 on a 16-host, two-chassis allocation; \(f\) includes
the edge from the last host back to the first. The historical default
pattern is the one realized on Pair I; Pair II has the same \(f\).}
\label{tab:terms}
\begin{tabularx}{\linewidth}{@{}>{\raggedright\arraybackslash}p{.22\linewidth}Y@{}}
\toprule
Term & Meaning in this report \\
\midrule
Node rank & Ordinal of the launch agent when one agent runs per host (\cref{sec:provenance}) \\
Worker rank & Global rank of a worker process; with \(k\) workers per agent, agent \(i\) holds ranks \(ki\) to \(ki+k-1\) \\
Rank producer & The layer whose assignment the workers finally receive \\
Declared layout & The intended host order, recorded as a manifest before launch \\
Delivered map & The (rank, host) pairs reported by the workers after process-group initialization \\
Pair I, Pair II & The two chassis pairs of the primary training comparison; Pair II is the primary contrast and Pair I carries a concurrency annotation \\
\midrule
Blocked & \code{AAAAAAAABBBBBBBB}, \(f=2/16\): each chassis holds one contiguous block of ranks \\
Uniform & \code{AAAABBBBAAAABBBB}, \(f=4/16\): the default's crossing count with evenly spaced crossings \\
Historical default & \code{AAAAABBBBABBBBAA}, \(f=4/16\): the order produced by sorting host IP addresses as text \\
Pairs of two & \code{AABB} repeated, \(f=8/16\); used in this report only in the single-chassis control with artificial labels \\
Interleaved & \code{AB} repeated, \(f=16/16\): every adjacent pair crosses \\
\bottomrule
\end{tabularx}
\end{table}

\subsection{Workloads, platforms, and comparison units}
\label{sec:units}

\begin{table}[tbp]
\centering
\caption{Measurement families and the unit of comparison. The four-node
  backend test records assignments, not communication performance.
  The HCCL collective runs use a separate set of chassis pairs from the
  primary training comparison.}
\label{tab:design}
\small
\begin{tabularx}{\linewidth}{@{}p{.23\linewidth}YY@{}}
\toprule
Case & Held fixed within the comparison & Readout \\
\midrule
Production rank trace & Four A800 hosts, one worker per host, the same reverse rank request & Requested and delivered rank per host \\
Cross-chassis GRPO & Eight hosts per chassis, eight dies per host, the same workload and bucketed refit within each pair & Mean seconds per training step, steps 3--6 \\
Single-chassis GRPO & Sixteen hosts on one chassis, same software override, artificial group labels & Actor-update and step time, steps 2--3 per round \\
HCCL microbenchmark & 16 hosts (128 dies) per chassis pair, fixed operation and message size & Per-run bandwidth or latency, one result per collective \\
A800/NCCL probes & Eight hosts with one GPU per host in each probe; pairs of selected permutations & All-reduce bus bandwidth; per-round FSDP step median \\
Job-level comparisons & Same workload, node set and seed within each matched job pair & Sum of recorded step wall times, all 58 steps \\
\bottomrule
\end{tabularx}
\end{table}

\runin{Workload and platform.} The primary workload is Qwen3-30B-class
mixture-of-experts post-training
with group relative policy optimization (GRPO)~\cite{deepseekmath}. The
historical stack uses Ascend 910C accelerators~\cite{ascend} and HCCL, with
verl~\cite{hybridflow} and a vLLM-Ascend rollout engine in the vLLM
family~\cite{vllm}. In GRPO, rollout generates
responses and the actor update changes the policy; \emph{weight refit}
then transfers updated weights to the inference engine. Grouping tensors
into larger transfer buckets changes refit independently of the rank
order. The two primary comparisons keep bucketed refit on and use
train batch 128 and micro-batch 32. The factorial comparison uses train
batch 256 and micro-batch 128, so its effects should not be subtracted
from those in the primary test. \Cref{tab:design} summarizes the other
comparisons. The source-audit versions are in \cref{app:paths}; the
measurement records are in \cref{app:measurements}.

\runin{Metrics.} For a given metric defined as time, if \(T_0\) is the declared comparison
arm and \(T_1\) is the alternative, the reported time saving is
\(100(1-T_1/T_0)\%\). The signed differences in the boundary comparisons
are \(100(T_1/T_0-1)\%\), so positive values indicate slower execution.
We use seconds when comparing two costs at equal exposure and label
bandwidth and latency separately. We do not combine actor-stage,
whole-step, and whole-job measurements.

\runin{Units and repeats.} The two cross-chassis comparisons use distinct
physical pairs in one cluster. Four consecutive steps in an arm estimate its local
steady-state mean; they are not four independent trials. We recompute
Pair I from its saved step-level extract. For Pair II the retained source
in the companion data is the archived run summary; we report its arm means at
that precision. We show observed paired differences or repeated runs
rather than construct a confidence interval for a population of clusters.
We flag the overlapping activity on Pair I and use Pair II as
the unflagged comparison.
The within-chassis test reverses the arm order on the same allocation to
check order-of-execution effects. It is a control with two rounds, not
two additional physical chassis.

\subsection{What each control can rule out}
\label{sec:contrast-design}

\runin{Launch probe.} The probe changes the rendezvous backend under the
same non-identity rank request. An identity request can agree with the
backend's recomputed order even if the backend discarded the input.

\runin{Training contrasts.} Blocked measures the consequence of
installing an available chassis-local order. The uniform arm holds the
default's crossing count fixed and changes the arrangement of crossings.
The within-chassis test uses the same kind of order override for all arms
in the absence of a physical chassis boundary. These contrasts answer
different questions; in particular, the within-chassis test does not
isolate the override overhead on the original cross-chassis runs. No
cross-chassis identity override was recorded.

\runin{Whole-job comparisons.} The same benchmark, seed and 58-step budget
within a pair hold the work prescription fixed. They do not ensure that
stochastic rollouts are identical. The clock is the sum of recorded step
times, including the first step; it does not include all elapsed time
from job submission. A second summary omits step 1 where both step
arrays are retained. This is a sensitivity check of the existing
times, not a new steady-state decision rule. We report the recorded
validation endpoints alongside the timing differences where the source
retains them.

\subsection{Checks and exclusions}

\runin{Pre-specified checks.} The historical protocols required usable
geometry before interpreting timing. For the primary ordering comparison the default had to show a
different crossing fraction from the blocked arm at runtime, and the
uniform order had to exceed the blocked time by at least 1.5 seconds.
Both pairs pass. An earlier attempt using equal-width names could not
deliver the intended default-versus-blocked contrast and is excluded
from that claim. An earlier synthetic experiment drew all its hosts
from one chassis while treating two sets of labels as physical tiers;
its fit is excluded. The single-chassis data we retain were collected
as a control with that physical condition known.

\runin{Retained observations.} We retain the HCCL launch that produced no
timing in the run count,
the low bandwidth points from completed runs, and both inclusion choices
for the factorial timing comparison. The original NVIDIA probe and
job-level timing decisions are also kept: a modified order-selection
protocol does not turn its small bandwidth difference into a verdict
on all orders, and a measured MATH job saving is distinct from a
successful forecast. \Cref{tab:decisions} gives the original
thresholds; the additional comparisons and presentation in this report
do not replace them.

\section{When remapping costs time}
\label{sec:results}

\subsection{Crossing a chassis boundary}
\label{sec:crossing}

\begin{figure}[tbp]
  \centering
  \includegraphics[width=\linewidth]{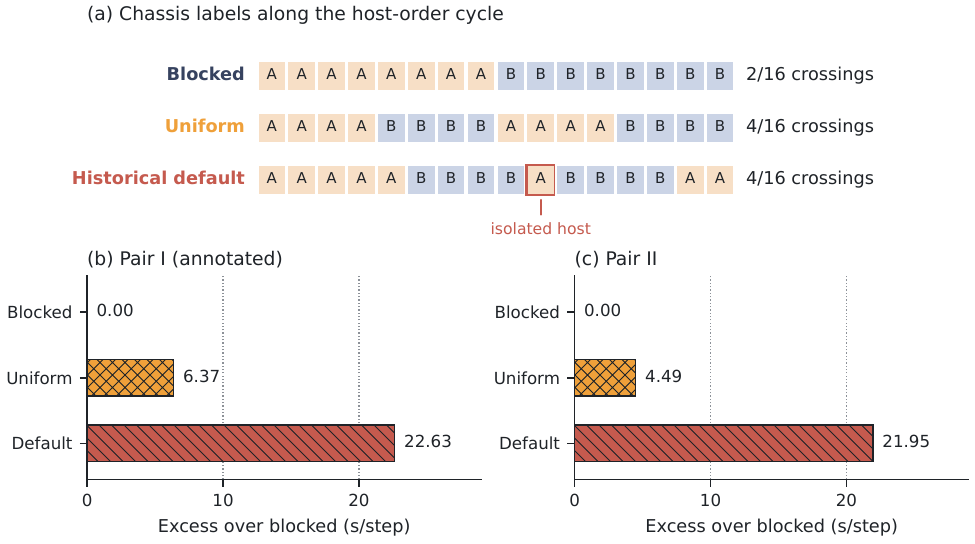}
  \caption{Top: chassis labels in the 16-host cycle for the three
  orderings. The default pattern shown is the mixed-width case in Pair I,
  whose timing carries a concurrency annotation.
  Edge counts include cycle closure. Bottom: measured step-time excess
  over blocked on each chassis pair. The uniform and historical default
  orders have four crossings each. The worker-to-link route was not measured.}
  \label{fig:ordering}
\end{figure}

\begin{table}[tbp]
  \centering
  \caption{Steady-state mean step time in seconds on two 128-die chassis
  pairs. All three arms use the same bucketed refit within a pair. The
  saving uses the historical default as the denominator. Pair I is
  recomputed from steps 3--6 and is annotated for concurrent debugging
  activity elsewhere on the cluster. Pair II uses the retained run summary.}
  \label{tab:ordering}
  \begin{tabular}{@{}lcrr@{}}
\toprule
Host order & Crossings & Pair I (s) & Pair II (s) \\
\midrule
Blocked & 2/16 & 155.13 & 156.70 \\
Uniform & 4/16 & 161.49 & 161.19 \\
Historical default & 4/16 & 177.76 & 178.65 \\
Seconds saved (blocked vs. default) & -- & 22.63 & 21.95 \\
Time saved (default denominator) & -- & 12.7\% & 12.3\% \\
\bottomrule
\end{tabular}

\end{table}

\runin{Finding \#1: On a fixed allocation, the historical order costs
12.3\% per step.} On the primary pair (Pair II), chassis-contiguous ranks
reduce the mean step time from 178.65 to 156.70 seconds, saving 21.95 seconds or 12.3\%
(\cref{tab:ordering}). The annotated Pair I records 177.76 versus
155.13 seconds, a saving of 22.63 seconds or 12.7\%. Each comparison keeps
the same 16 nodes. The blocked order agrees with numeric order on these
allocations; the agreement is not required by the layout.

\runin{Finding \#2: The crossing count does not determine the cost.}
The uniform order has the same crossing fraction as the default, \(4/16\).
On Pair II its step takes 161.19 seconds: 4.49 seconds above blocked but
17.46 seconds below default. Pair I gives the same ordering of the three
arms with an annotated 16.26-second gap between default and uniform.
The crossing count alone does not explain these observations at a fixed
scale and batch setting. In the observed default
pattern, one host has both circular neighbours across the chassis
boundary; crossing positions are spread more evenly in the uniform
order (\cref{fig:ordering}). We did not isolate the cost of that
stranded host.

\runin{Caveats.} There is one difference besides the mapping: the
default runs without the override used by the other two arms, and an
identity override on the default mapping was not measured. Pair I is
an annotated observation because light debugging activity overlapped
part of its default run. \Cref{sec:validity} discusses both.

\subsection{Controls with small effects}
\label{sec:boundaries}

\begin{figure}[tbp]
  \centering
  \includegraphics[width=\linewidth]{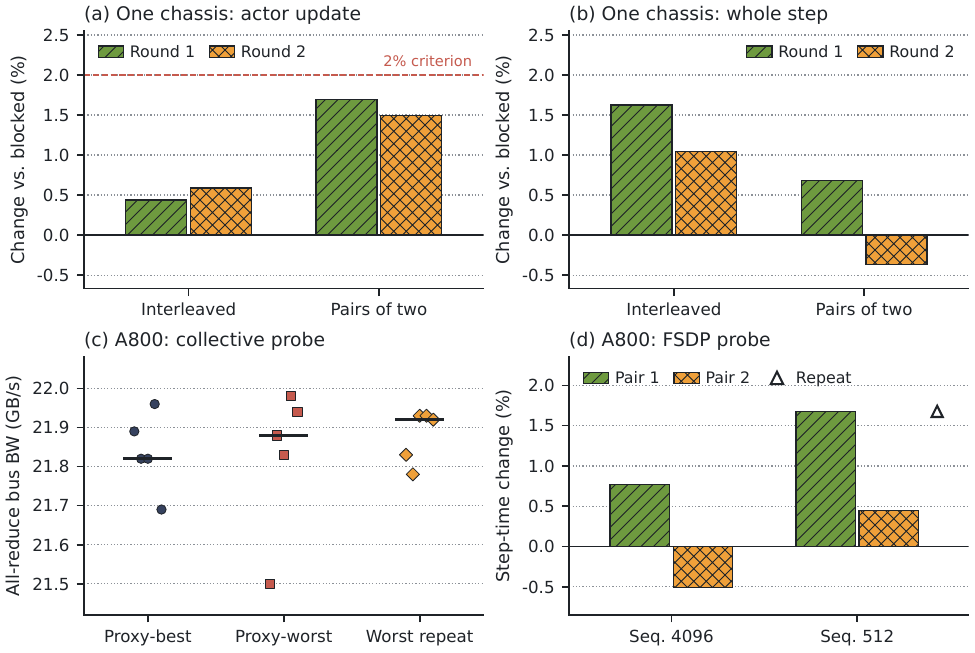}
  \caption{Boundary comparisons. (a,b) Changes from the blocked order
  on one Ascend chassis; rounds run in opposite arm order. The 2\% line
  is the historical actor-update criterion and is not a threshold for
  the whole step. (c) Eight-node NCCL all-reduce rounds; the right
  group repeats the same permutation as the middle group. Short
  horizontal ticks denote medians. (d) FSDP step differences between
  proxy-selected orders, paired within sequence length. The triangle
  is a same-order repeat, not another mapping comparison.}
  \label{fig:controls}
\end{figure}

\runin{Finding \#3: Without a physical boundary, reordering changes time
by about 2\% or less.} Within one Ascend chassis and on the tested A800
site, none of the reorderings approached the cross-chassis effect.

\runin{One physical chassis.} We used artificial group labels to create the same classes of
permutation while keeping every host inside a single chassis. All
orders used the override and the realized geometry was checked.
Compared with blocked in the same round, the interleaved order
increases actor-update time by 0.44\% and 0.59\%; the pairs-of-two
order increases it by 1.69\% and 1.50\%. Both rounds are below
the pre-established 2\% actor-update threshold. Whole-step values are
shown separately in \cref{fig:controls} and \cref{tab:intra}.

\runin{A second platform.} On the commercial A800 allocation, an all-reduce probe first measured
all 28 node pairs at the logged 64 MB setting. Pair values ranged from
16.38 to 18.68 GB/s. A search over circular orders scored each by its
minimum adjacent-pair bandwidth and selected the best and worst
\emph{proxy} orders. The search was not a measurement of all orders.
In five rounds per arm at the logged 512 MB setting, the two distinct
orders yielded median bus bandwidths of 21.82 and 21.88 GB/s
(about 0.27\% apart). A third arm in the same allocation, named
\emph{natural} in the run log, used the same order as the proxy-worst
and returned 21.92 GB/s. Its difference from the earlier occurrence of
that order is about 0.18\%.

The FSDP probe on a separate A800 allocation told a similar but weaker
story. Its pairwise step-time differences range from \(-0.51\%\) to
\(+1.68\%\) across the two tested sequence lengths. The short-sequence
proxy-best order alone shifts by about 1.7\% between its two runs.
The median-time criteria place the FSDP experiment between the
pre-established positive and null thresholds
(\cref{tab:fsdp}). These observations establish the resolution of
the tests at this site. They do not establish that the fabric is
physically flat or that all placements on NCCL are equivalent. The
Ascend and A800 comparisons use different workloads and cannot
separate effects of hardware from those of the collective library.

\subsection{Collective sensitivity at large and small message sizes}
\label{sec:collectives}

\begin{figure}[tbp]
  \centering
  \includegraphics[width=\linewidth]{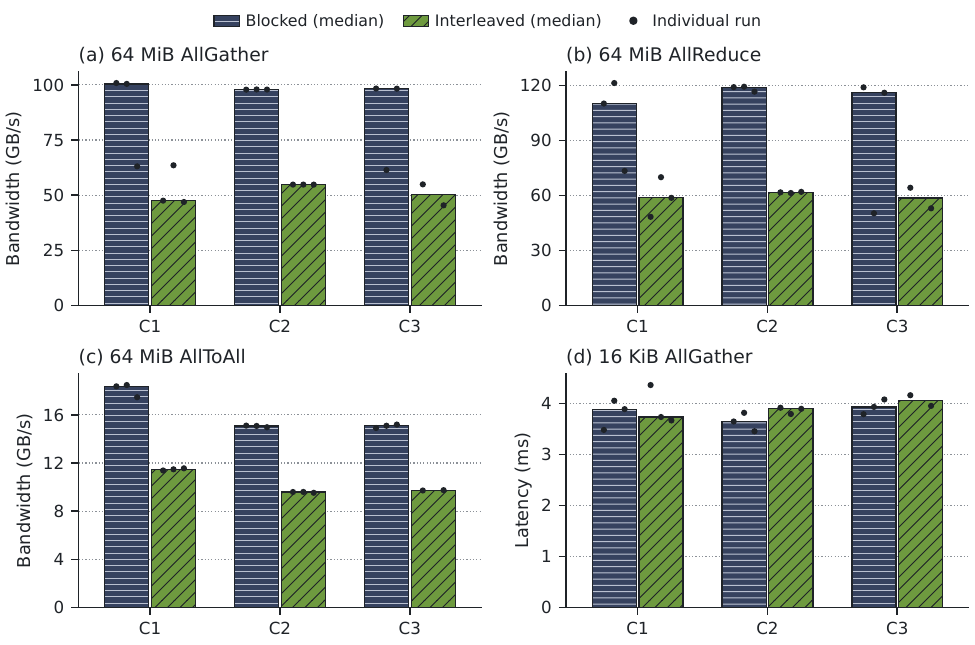}
  \caption{HCCL benchmark with 128 ranks per allocation on three
  chassis pairs. Each dot is one successful run; each bar is the
  within-order median. Results include two low blocked bandwidth
  observations. One interleaved launch on C3 failed before producing
  measurements and is not imputed. Large-message panels use the
  harness's operation-specific bandwidth readout; compare orders
  within, not rates across, panels.}
  \label{fig:collectives}
\end{figure}

\runin{Finding \#4: Large collectives are sensitive to the chassis
boundary; small ones are not.} Across three other Ascend chassis pairs,
we held the collective and the nodes fixed and compared blocked to fully interleaved ranks. Large-message
AllGather reached 97.9--100.5 GB/s in the blocked order and
47.5--54.8 GB/s in the interleaved order (pair-wise medians,
\cref{fig:collectives}). Switching orders changes the crossing count
as well as its distribution, unlike the equal-\(f\) training comparison.
The large-message AllReduce and AllToAll show the same direction;
16 KiB AllGather latency changes little in the observed runs.
These tests show that aggregate communication under a large transferred
volume can be sensitive to the chassis boundary even when a small
message probe is not. They do not identify the limiting link or
equate a collective rate ratio with a training speedup.

\subsection{Ordering and communication refit are separate changes}
\label{sec:factorial}

\begin{figure}[tbp]
  \centering
  \includegraphics[width=\linewidth]{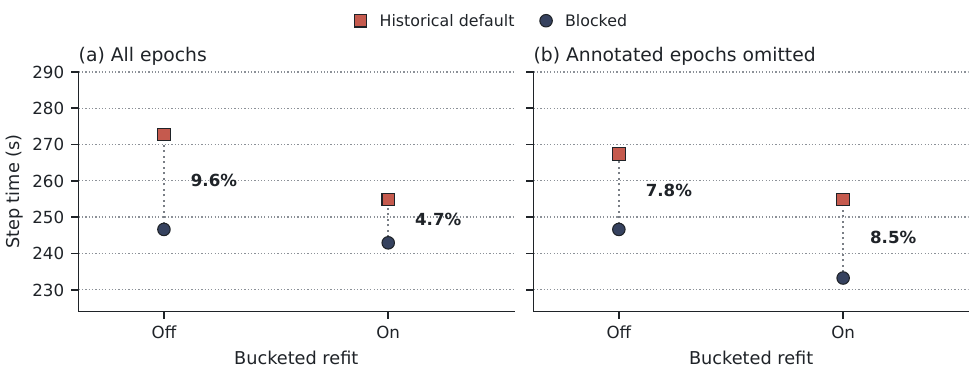}
  \caption{Two-by-two comparison of ordering and weight refit on
  the same training regime, with all recorded epochs and with the
  historical annotated epochs omitted. Each label is the time
  saving from historical default to blocked at the indicated refit
  setting. The two panels are alternative summaries of the same
  measurements, not independent tests.}
  \label{fig:factor}
\end{figure}

\runin{Finding \#5: Ordering saves time with or without bucketed refit.}
With bucketed refit disabled, the default-to-blocked comparison in
the factorial saves 9.6\% using all epochs. With bucketed refit on,
it saves 4.7\%. Omitting the two historically annotated epochs gives
7.8\% and 8.5\%, respectively
(\cref{fig:factor} and \cref{tab:factor}). The direction of the ordering contrast
survives either choice. The interaction and the size of the contrasts
are sensitive to the inclusion decision. We do not use the smaller
sample to estimate a stable additive decomposition of total time.

\begin{table}[tbp]
  \centering
  \caption{Paired job timing and validation. The two savings columns
  use all 58 recorded steps and steps 2--58, respectively, with the
  historical arm as denominator. Changing exposed configurations
  combines ordering and bucketed refit; immune configurations are
  already blocked. Score is changed minus historical in percentage
  points (pp); \(\lvert\Delta\rvert\) indicates that only the
  absolute difference is retained. A dash indicates no step array
  or no specific timing/forecast qualification.}
  \label{tab:jobs}
  \small
  \begin{tabular}{@{}lrrrrrl@{}}
\toprule
Job pair & Stock (h) & Changed (h) & Save all & Save 2--58 & Score (pp) & Note \\
\midrule
GSM8K, exposed 1 & 3.58 & 3.03 & 15.3\% & 17.6\% & -0.38 & -- \\
GSM8K, exposed 2 & 3.56 & 3.03 & 15.0\% & 17.5\% & $|\Delta|=0.30$ & -- \\
GSM8K, immune 1 & 3.59 & 3.34 & 7.0\% & -- & +0.91 & Drift flagged \\
GSM8K, immune 2 & 3.23 & 3.04 & 5.7\% & 7.4\% & $|\Delta|=0.08$ & -- \\
MATH, exposed & 7.92 & 7.02 & 11.4\% & 12.0\% & +0.02 & Forecast missed \\
\bottomrule
\end{tabular}

\end{table}

\begin{figure}[tbp]
  \centering
  \includegraphics[width=\linewidth]{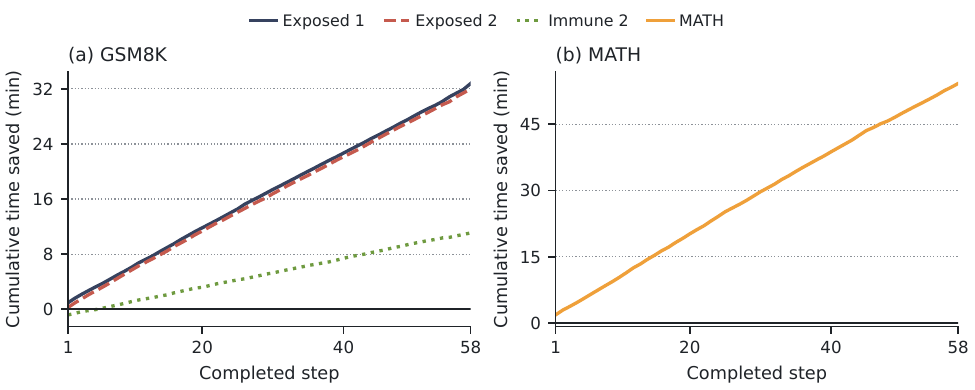}
  \caption{Cumulative difference in recorded step wall time for the
  four matched jobs with saved step arrays. The right panel is the
  longer MATH job, with a different vertical scale. All curves start
  with step 1. The annotated immune job in \cref{tab:jobs} has no
  step array in the companion data.}
  \label{fig:jobs}
\end{figure}

\runin{Whole-job time.} On the two exposed GSM8K pairs, the joint change
reduced total recorded
time by 15.0--15.3\%. Both gains remain when the first recorded step is
omitted (17.5--17.6\%). On the unflagged immune pair the first step
with the changed configuration is about 49 seconds slower, yet the
58-step result still saves 5.7\%. The other immune pair returns 7.0\%
with a drift annotation. These two comparisons change refit on an
already blocked map. The MATH pair saves 11.4\% with both changes,
but its forecast fails the original decision rule. The per-step and
factorial results do not furnish a rank-only whole-job estimate.

\runin{Validation scores.} The same-pair endpoint differences meet the
historical one-point
criterion, including a 0.38-point decrease on one exposed GSM8K pair
(\cref{tab:jobs}). Both the magnitude and sign are retained when
available. This criterion was applied to aggregate benchmark scores;
there are no matched per-input outputs to test equivalence. The
separate three-seed control in \cref{sec:quality} concerns refit only,
not the joint change or pure rank ordering.

\section{Diagnosis and recommendations}
\label{sec:diagnosis}

\subsection{Configuration, verification, and action}

The \sys{} check follows three steps (\cref{fig:overview}).

\runin{Step 1: Declare.} Before launch, record the intended host order,
launcher version and backend. The \sys{} checker compares lexical and
numeric order.
It reports crossing exposure only when the physical-domain table
covers every host. A generated manifest describes the numeric order;
an operator who has already chosen another layout must supply that
layout as the expectation. An address is not a physical coordinate.
For example, on a later 8+8 allocation the two chassis' addresses
still interleave after numeric sorting. On the saved domain listing,
both sorts have \(f=8/16\), whereas blocking by physical domain gives
\(f=2/16\). That calculation distinguishes two candidate orders,
not their training times.

\runin{Step 2: Verify.} After process-group initialization, every worker
supplies a
\((\mathrm{rank},\mathrm{hostname})\) record to the startup check.
Rank zero compares the delivered order with the nonempty manifest
and checks that each host occupies one contiguous rank block. With
no explicit expected order it checks natural ordering instead.
Rank zero broadcasts the verdict. A detected mismatch is logged;
the opt-in abort policy raises on a negative verdict on all
participating ranks. The check neither repairs a mapping nor
guarantees that a broken process group can complete its collectives.
It gathers one record per worker once per check, relying on the
existing process group and allocating no training slots.

\runin{Step 3: Act.} The procedure separates a correct layout that was
changed in transit from a delivered layout that lacks the desired
locality. In the
first case, change the producer or use a backend that consumes the
declared order. In the second case, inspect the physical domains and
the actual process groups, including device identifiers where the
requirement depends on them. The implemented manifest check observes
host blocks; it does not validate arbitrary device meshes. When the
delivered groups already follow the intended layout, this procedure
can confirm it, with no additional performance gain implied.

\runin{Node rank versus worker rank.} The recorded tests show why this
distinction matters. On 16 hosts with one worker each, a host manifest is
also a per-rank host list. At eight workers per host, directly
comparing a 128-entry worker list to a 16-entry manifest rejects a
correct map. On a 128-rank Gloo test the pre-correction checker made
that mistake. The corrected comparison accepted the contiguous case
and rejected both a wrong manifest and deliberately interleaved rank
blocks. \Cref{tab:attestor} lists the corresponding outcomes. These
are constructed cases, not an estimate of detection accuracy in a fleet.

\begin{table}[tbp]
\centering
\caption{Recorded startup-check trials on one site using Gloo. Each
count is an agreement count within one process group, not independent
trials. The 128-rank entries come from the archived test report.}
\label{tab:attestor}
\begin{tabular}{@{}llrr@{}}
\toprule
Check & Input case & Ranks & Result \\
\midrule
Host-manifest check & Correct manifest, one rank per host & 16 & 16 pass \\
Host-manifest check & Wrong manifest, one rank per host & 16 & 16 abort \\
Pre-correction comparison & Correct manifest, contiguous blocks & 128 & 128 abort \\
Block-aware comparison & Wrong manifest & 128 & 128 abort \\
Block-aware comparison & Correct and contiguous & 128 & 128 pass \\
Block-aware comparison & Correct host order, interleaved ranks & 128 & 128 abort \\
\bottomrule
\end{tabular}
\end{table}

\subsection{One host order, several process groups}
\label{sec:domains}

\begin{figure}[tbp]
\centering
\includegraphics[width=\linewidth]{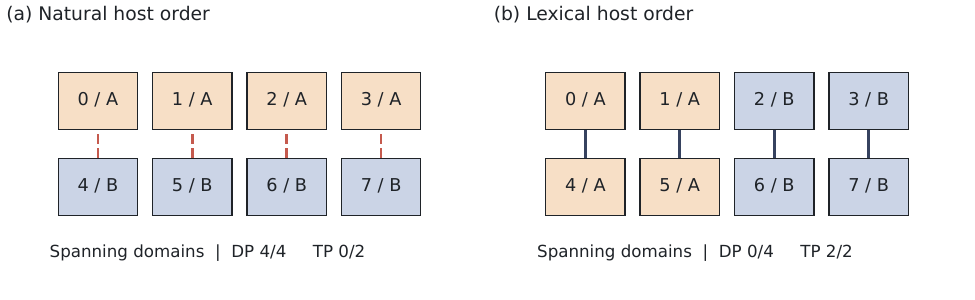}
\caption{Same \(2\times4\) process mesh, two assignments to the
labelled host domains. Each row is a tensor-parallel (TP) group, and
each column is a data-parallel (DP) group. The rank groups were
instantiated using Gloo; A and B were logical chassis labels in the
example. The marks represent group membership, not measured traffic.}
\label{fig:groups}
\end{figure}

\runin{Lesson: check the group that matters.} In an eight-process
reproduction, the same \(2\times4\) data-parallel
by tensor-parallel mesh yielded the same groups in rank space
under two host orders. Their physical interpretations differed
(\cref{fig:groups}). With the natural order, all four data-parallel
groups and neither tensor-parallel group spanned the two labelled
domains. With the lexical order, neither data-parallel group but both
tensor-parallel groups spanned them. This is a group-membership example
with synthetic domain labels; it is not a timing measurement. A
separate check in the same reproduction used four ranks per intended
intra-node group on hosts with two local ranks. Both of those groups
spanned multiple hosts despite a natural host order. In general,
one needs to test a statement about the actual group (for example,
that it resides on one host) rather than just test whether two sorts
agree. These checks cannot choose the fastest multi-domain layout
without knowing which groups communicate and how much.

\subsection{What the upstream changes cover}

\begin{table}[tbp]
\centering
\caption{Version status of upstream changes related to the observed
producers. The two ordering changes were checked on 24 November 2026 and
the warning on 2 December 2026. None of the changes adds a physical
domain input.}
\label{tab:patches}
\small
\begin{tabularx}{\linewidth}{@{}lYY@{}}
\toprule
Upstream change & Scope & State \\
\midrule
PyTorch \#194186~\cite{torchfix}
& Natural node-address key with deterministic ties in dynamic rendezvous
& Merged as \code{92050d6bb}; not a claim about every deployed release \\
verl \#7160~\cite{verlfix}
& Numeric IP key for Ray placement groups
& Open at the recorded check \\
PyTorch \#182374~\cite{torchwarn}
& Warning when a non-zero \code{-{}-node-rank} is passed to a non-\code{static} backend
& Merged as \code{bc2d54038da4}; present in 2.13.0, absent from 2.11.0 and 2.12.0 \\
\bottomrule
\end{tabularx}
\end{table}

\runin{Lesson: a better sort key is not a declared layout.} PyTorch
\#194186 replaces the key used when enumerating
participants, not the producer itself (\cref{tab:patches}). Supplying an
explicit arbitrary map and obtaining numeric order are still different
operations. The verl change similarly affects one producer and does not
make numeric IP order topology-aware. Zero padding keeps the two sorts
consistent for otherwise matching names; it cannot substitute for
verification that the desired order was installed. In configurations
that must realize an explicit order, use a backend that consumes it and
check the delivered mapping after launch.

\subsection{Recommendations}
\label{sec:recommendations}

The findings suggest the following practices. Each follows from the
section cited; none was evaluated as a policy across a fleet.

\runin{For operators.}
\begin{enumerate}[itemsep=2pt,topsep=3pt]
\item When a launch passes explicit node ranks to \code{torchrun}, use the
  \code{static} backend. Under \code{c10d}, treat the value as advisory
  and verify the delivered map (\cref{sec:backend}).
\item Record the delivered (rank, host) map at startup and compare it
  with the declared layout before attributing a slowdown to the network
  or changing the allocation (\cref{sec:diagnosis}).
\item Supply a physical-domain table. Address order is not a physical
  coordinate: on one saved domain listing, both lexical and numeric order
  gave \(f=8/16\), against \(2/16\) for blocking by domain
  (\cref{sec:diagnosis}).
\item Test the property of the process groups that matters, for example
  that a tensor-parallel group resides on one host, rather than whether
  two sorts agree (\cref{sec:domains}).
\item Zero-padded host names keep lexical and numeric order consistent,
  but they do not make an explicit layout authoritative
  (\cref{tab:patches}).
\end{enumerate}

\runin{For launcher and framework maintainers.}
\begin{enumerate}[resume,itemsep=2pt,topsep=3pt]
\item Warn or fail when a rank input is accepted but not consumed by
  the selected backend. Recent \code{torchrun} releases now warn for
  \code{-{}-node-rank}~\cite{torchwarn}; other launchers and framework
  controllers that reorder hosts can do the same (\cref{sec:backend}).
\item Log which layer produced the final rank and the resulting
  (rank, host) map, so that the delivered layout can be audited after
  the fact (\cref{fig:overview}).
\item Accept a declared layout as an input where the caller has one,
  rather than only changing the sort key (\cref{tab:patches}).
\end{enumerate}

\section{Threats to validity}
\label{sec:validity}

This section collects the restrictions stated locally in
\cref{sec:method,sec:results,sec:diagnosis}, grouped by the kind of
inference they limit.

\runin{Internal validity.} The historical default ran without the order
override used by the blocked and uniform arms, and an identity override
on the default mapping was not measured; the single-chassis control
varies the same kind of override without a boundary but does not isolate
it on the cross-chassis runs. Light debugging activity elsewhere on the
cluster overlapped part of Pair I's default run, with an unmeasured
effect, so Pair II is the primary contrast. Four consecutive steps per
arm estimate a local steady-state mean; they are not independent trials,
and no confidence interval for a population of clusters is given. Pair
II survives only as archived arm means, so its step-to-step variation
cannot be shown. In the factorial, the sizes of the ordering and refit
effects depend on whether two annotated epochs are included; both
versions are reported. Whole-job comparisons change ordering and refit
together, hold the work prescription but not the stochastic rollouts
fixed, and time the sum of recorded steps rather than all elapsed time.

\runin{Construct validity.} The crossing fraction \(f\) counts host
adjacencies in a circular order. It does not count worker-level
transfers or reconstruct a collective library's channels and routes. The
equal-\(f\) comparison shows that \(f\) is not sufficient to predict the
cost, but it does not identify what is; the stranded host in the default
pattern is a candidate explanation that was not isolated. HCCL bandwidth
uses the harness's operation-specific definitions, and a collective rate
ratio is not a training speedup. The validation criterion was applied to
aggregate benchmark scores; no per-input outputs exist to test
equivalence.

\runin{External validity.} The training timing evidence comes from one main
post-training stack (verl with a vLLM-Ascend rollout engine and HCCL on
Ascend 910C) on selected two-chassis allocations in one cluster. The
A800 measurements add a second platform but use different workloads, so
hardware and collective-library effects cannot be separated. The source
audit covers selected versions and branches; its path counts are not an
incidence of defects in deployments, and upstream changes
(\cref{tab:patches}) alter some producers after the audited versions; in
particular, the absence of a diagnostic under \code{c10d} applies to the
measured releases, not to PyTorch 2.13 and later. The
public host-list sample measures naming discordance in inputs, not
production incidence or runtime performance. The startup-check trials
are constructed cases, not a detection rate in a fleet.

\runin{Reproducibility.} The companion package regenerates every figure
and data table from recorded observations on a CPU (\cref{app:artifact}).
It does not rerun the accelerator experiments, and some historical values
exist only as contemporaneous aggregates; synthetic per-step values are
not substituted for them. Source-audit statements are pinned to the
repository snapshots in \cref{app:paths} and can be rechecked without
hardware, and the single-machine launch tests in \cref{tab:desk-tests}
need only a CPU build of PyTorch. The production trace and the Ascend
training runs cannot be repeated by readers.

\section{Conclusion}
\label{sec:conclusion}

Recovering the intended rank map and choosing a fast one are separate
tasks. This report addressed the first. In the audited launch paths, the
final rank can come from a rendezvous backend or a framework controller
rather than from the caller, and the launch succeeds either way. When
that happened in the measured verl path, ordering the same hosts by
chassis rather than by IP text reduced steady-state step time by 12.3\%
on the primary Ascend pair, and two orders with the same crossing count
still differed by 17.46 seconds per step. The smaller differences within
one chassis and on the tested A800 allocations delimit that result.

The practical consequence is a check, not a new placement method:
compare the delivered worker map with the declared one before changing
the allocation or blaming the fabric (\cref{sec:recommendations}). The
measurements quantify particular order changes in the observed stack,
not a benefit for a job whose mapping already satisfies its placement
constraints.

Three questions remain open. What in the collective library's plan makes
equal-crossing orders differ in cost? Do the same order changes have
comparable costs on other tiered platforms and training stacks? And how
do complete recovery runtimes compare when allocation, failure event
and spare budget are held fixed?

\section*{Data and code availability}
The companion package described in \cref{app:artifact} contains the
recorded observations, the figure renderer and the inputs used to
generate the data tables. It regenerates every figure and data table
without a cluster, model weights or network access. It does not rerun
the accelerator experiments. Audited source versions are listed in
\cref{app:paths}.

\begingroup
\raggedright
\setlength{\bibsep}{3pt plus 1pt minus 1pt}
\bibliographystyle{elsarticle-num}
\bibliography{refs}

\begin{thebibliography}{10}
\expandafter\ifx\csname url\endcsname\relax
  \def\url#1{\texttt{#1}}\fi
\expandafter\ifx\csname urlprefix\endcsname\relax\def\urlprefix{URL }\fi
\expandafter\ifx\csname href\endcsname\relax
  \def\href#1#2{#2} \def\path#1{#1}\fi

\bibitem{agarwal}
T.~Agarwal, A.~Sharma, L.~V. Kal{\'e}, Topology-aware task mapping for reducing
  communication contention on large parallel machines, in: Proceedings of the
  20th IEEE International Parallel and Distributed Processing Symposium
  (IPDPS), 2006.
\newblock \href {https://doi.org/10.1109/IPDPS.2006.1639379}
  {\path{doi:10.1109/IPDPS.2006.1639379}}.

\bibitem{hoefler}
T.~Hoefler, M.~Snir, Generic topology mapping strategies for large-scale
  parallel architectures, in: Proceedings of the International Conference on
  Supercomputing (ICS), ACM, 2011, pp. 75--84.
\newblock \href {https://doi.org/10.1145/1995896.1995909}
  {\path{doi:10.1145/1995896.1995909}}.

\bibitem{treematch}
E.~Jeannot, G.~Mercier, F.~Tessier, Process placement in multicore clusters:
  Algorithmic issues and practical techniques, IEEE Transactions on Parallel
  and Distributed Systems 25~(4) (2014) 993--1002.
\newblock \href {https://doi.org/10.1109/TPDS.2013.104}
  {\path{doi:10.1109/TPDS.2013.104}}.

\bibitem{megatron}
D.~Narayanan, M.~Shoeybi, J.~Casper, P.~LeGresley, M.~Patwary, V.~Korthikanti,
  D.~Vainbrand, P.~Kashinkunti, J.~Bernauer, B.~Catanzaro, A.~Phanishayee,
  M.~Zaharia, Efficient large-scale language model training on {GPU} clusters
  using {Megatron-LM}, in: Proceedings of the International Conference for High
  Performance Computing, Networking, Storage and Analysis (SC), ACM, 2021, pp.
  1--15.
\newblock \href {https://doi.org/10.1145/3458817.3476209}
  {\path{doi:10.1145/3458817.3476209}}.

\bibitem{arnold}
G.~He, Y.~Jiang, W.~Xiao, K.~Jiang, S.~Wang, J.~Wang, Z.~Du, Z.~Jiang,
  X.~Zhang, B.~Yuan, E.~Yoneki, Efficient pre-training of {LLMs} via
  topology-aware communication alignment on more than 9600 {GPUs}, in: Advances
  in Neural Information Processing Systems, Vol.~38, 2025,
  \href{https://arxiv.org/abs/2509.15940v1}{Author version}.
\newblock \href {https://doi.org/10.52202/085713-4921}
  {\path{doi:10.52202/085713-4921}}.

\bibitem{ncclx}
M.~Si, P.~Balaji, Y.~Chen, C.-H. Chu, A.~Gangidi, S.~Hasan, S.~Iyengar,
  D.~Johnson, et~al., Collective communication for 100k+ {GPUs}, arXiv preprint
  arXiv:2510.20171 (2025).
\newblock \href {https://doi.org/10.48550/arXiv.2510.20171}
  {\path{doi:10.48550/arXiv.2510.20171}}.

\bibitem{torchrunmain}
{PyTorch contributors}, {torchrun} ({Elastic Launch}): Definitions,
  \href{https://docs.pytorch.org/docs/main/distributed/elastic/run.html}{PyTorch
  documentation, main branch}, accessed 2 December 2026 (2026).

\bibitem{torchwarn}
{PyTorch contributors}, Clarify that \texttt{-{}-node-rank} is only used with
  static rendezvous, PyTorch pull request \#182374,
  \href{https://github.com/pytorch/pytorch/commit/bc2d54038da4a8756949300c2201842492d75f9a}{merged
  commit \texttt{bc2d54038da4}} (2026).

\bibitem{rubik}
A.~Bhatele, T.~Gamblin, S.~H. Langer, P.-T. Bremer, E.~W. Draeger, B.~Hamann,
  K.~E. Isaacs, A.~G. Landge, J.~A. Levine, V.~Pascucci, M.~Schulz, C.~H.
  Still, Mapping applications with collectives over sub-communicators on torus
  networks, in: International Conference for High Performance Computing,
  Networking, Storage and Analysis (SC), 2012,
  \href{https://www.sci.utah.edu/~aaditya/papers/bhatele-rubik-mapping-sc12.pdf}{Author
  version}.
\newblock \href {https://doi.org/10.1109/SC.2012.75}
  {\path{doi:10.1109/SC.2012.75}}.

\bibitem{cloudcollectives}
L.~Luo, J.~Nelson, A.~Krishnamurthy, L.~Ceze, Cloud collectives: Towards
  cloud-aware collectives for {ML} workloads with rank reordering, arXiv
  preprint arXiv:2105.14088 (2021).
\newblock \href {https://doi.org/10.48550/arXiv.2105.14088}
  {\path{doi:10.48550/arXiv.2105.14088}}.

\bibitem{megascale}
Z.~Jiang, H.~Lin, Y.~Zhong, Q.~Huang, Y.~Chen, et~al., {MegaScale}: Scaling
  large language model training to more than 10,000 {GPUs}, in: 21st USENIX
  Symposium on Networked Systems Design and Implementation (NSDI), USENIX
  Association, 2024, pp. 745--760,
  \href{https://www.usenix.org/conference/nsdi24/presentation/jiang-ziheng}{Proceedings}.

\bibitem{prism}
A.~Golden, M.~Kuchnik, S.~Hsia, Z.~DeVito, G.-Y. Wei, D.~Brooks, C.-J. Wu,
  {PRISM}: Probabilistic runtime insights and scalable performance modeling for
  large-scale distributed training, arXiv preprint arXiv:2510.15596 (2025).
\newblock \href {https://doi.org/10.48550/arXiv.2510.15596}
  {\path{doi:10.48550/arXiv.2510.15596}}.

\bibitem{taccl}
A.~Shah, V.~Chidambaram, M.~Cowan, S.~Maleki, M.~Musuvathi, T.~Mytkowicz,
  J.~Nelson, O.~Saarikivi, R.~Singh, {TACCL}: Guiding collective algorithm
  synthesis using communication sketches, in: 20th USENIX Symposium on
  Networked Systems Design and Implementation, USENIX Association, 2023, pp.
  593--612,
  \href{https://www.usenix.org/conference/nsdi23/presentation/shah}{Proceedings}.

\bibitem{hori}
A.~Hori, K.~Yoshinaga, T.~H{\'e}rault, A.~Bouteiller, G.~Bosilca, Y.~Ishikawa,
  Overhead of using spare nodes, The International Journal of High Performance
  Computing Applications 34~(2) (2020) 208--226,
  \href{https://icl.utk.edu/~herault/papers/105\%20-\%20Overhead\%20of\%20Using\%20Spare\%20Nodes\%20-\%20IJHPCA\%20(2020).pdf}{Author's
  full text}.
\newblock \href {https://doi.org/10.1177/1094342020901885}
  {\path{doi:10.1177/1094342020901885}}.

\bibitem{dlrover}
{DLRover contributors}, {DLRover} topology-aware rendezvous and node metadata,
  \href{https://github.com/intelligent-machine-learning/dlrover/tree/e35b1ad90e2928ca6bacf5d22117f713566c5cb0/dlrover/python}{Source
  snapshot \texttt{e35b1ad90e29}} (2026).

\bibitem{nvrx}
{NVIDIA}, In-process rank assignment in {nvidia-resiliency-ext},
  \href{https://github.com/NVIDIA/nvidia-resiliency-ext/blob/49af0b03f14550d36a60dcfebd573848b5fd8435/src/nvidia_resiliency_ext/inprocess/rank_assignment.py}{Source
  snapshot \texttt{49af0b03f145}} (2026).

\bibitem{oobleck}
I.~Jang, Z.~Yang, Z.~Zhang, X.~Jin, M.~Chowdhury, Oobleck: Resilient
  distributed training of large models using pipeline templates, in:
  Proceedings of the 29th Symposium on Operating Systems Principles (SOSP),
  ACM, 2023, pp. 382--395.
\newblock \href {https://doi.org/10.1145/3600006.3613152}
  {\path{doi:10.1145/3600006.3613152}}.

\bibitem{trainmover}
C.~Lao, J.~Gao, J.~Cao, Z.~Zhang, P.~Zhang, J.~Duan, Z.~Zheng, Y.~Guan, Y.~Xu,
  Y.~Li, Z.~Qian, A.~Akella, M.~Yu, E.~Zhai, D.~Cai, J.~Zhou, {TrainMover}: An
  interruption-resilient runtime for {ML} training, in: 20th USENIX Symposium
  on Operating Systems Design and Implementation, USENIX Association, 2026, pp.
  2047--2064,
  \href{https://www.usenix.org/conference/osdi26/presentation/lao}{Proceedings}.

\bibitem{pytorchdist}
S.~Li, Y.~Zhao, R.~Varma, O.~Salpekar, P.~Noordhuis, T.~Li, A.~Paszke,
  J.~Smith, B.~Vaughan, P.~Damania, S.~Chintala, {PyTorch} distributed:
  Experiences on accelerating data parallel training, Proceedings of the VLDB
  Endowment 13~(12) (2020) 3005--3018.
\newblock \href {https://doi.org/10.14778/3415478.3415530}
  {\path{doi:10.14778/3415478.3415530}}.

\bibitem{torchaudit}
{PyTorch contributors}, {PyTorch} distributed launch and elastic agent code,
  \href{https://github.com/pytorch/pytorch/tree/7269437d655783a26cba32aa88195b741ff496aa/torch/distributed}{Source
  snapshot \texttt{7269437d6557}} (2026).

\bibitem{torchdocs}
{PyTorch contributors}, {torchrun} ({Elastic Launch}): Important notices,
  \href{https://docs.pytorch.org/docs/2.15/elastic/run.html\#important-notices}{PyTorch
  documentation, version 2.15} (2026).

\bibitem{slurm}
A.~B. Yoo, M.~A. Jette, M.~Grondona, {SLURM}: Simple {Linux} utility for
  resource management, in: Job Scheduling Strategies for Parallel Processing
  (JSSPP), Vol. 2862 of Lecture Notes in Computer Science, Springer, 2003, pp.
  44--60.
\newblock \href {https://doi.org/10.1007/10968987_3}
  {\path{doi:10.1007/10968987_3}}.

\bibitem{kubernetes}
B.~Burns, B.~Grant, D.~Oppenheimer, E.~Brewer, J.~Wilkes, Borg, {Omega}, and
  {Kubernetes}, ACM Queue 14~(1) (2016) 70--93.
\newblock \href {https://doi.org/10.1145/2898442.2898444}
  {\path{doi:10.1145/2898442.2898444}}.

\bibitem{ray}
P.~Moritz, R.~Nishihara, S.~Wang, A.~Tumanov, R.~Liaw, E.~Liang, M.~Elibol,
  Z.~Yang, W.~Paul, M.~I. Jordan, I.~Stoica, Ray: A distributed framework for
  emerging {AI} applications, in: 13th USENIX Symposium on Operating Systems
  Design and Implementation (OSDI), USENIX Association, 2018, pp. 561--577,
  \href{https://www.usenix.org/conference/osdi18/presentation/moritz}{Proceedings}.

\bibitem{verlsource}
{verl contributors}, {verl} single-controller {Ray} launcher,
  \href{https://github.com/verl-project/verl/blob/4a2cba76f7f605d2b9f56e640faaeaa71c2c7f71/verl/single_controller/ray/base.py}{Source
  snapshot \texttt{4a2cba76f7f6}} (2026).

\bibitem{deepseekmath}
Z.~Shao, P.~Wang, Q.~Zhu, R.~Xu, J.~Song, X.~Bi, H.~Zhang, M.~Zhang, Y.~K. Li,
  Y.~Wu, D.~Guo, {DeepSeekMath}: Pushing the limits of mathematical reasoning
  in open language models, arXiv preprint arXiv:2402.03300 (2024).
\newblock \href {https://doi.org/10.48550/arXiv.2402.03300}
  {\path{doi:10.48550/arXiv.2402.03300}}.

\bibitem{ascend}
H.~Liao, J.~Tu, J.~Xia, H.~Liu, X.~Zhou, H.~Yuan, Y.~Hu, Ascend: A scalable and
  unified architecture for ubiquitous deep neural network computing, in: IEEE
  International Symposium on High-Performance Computer Architecture (HPCA),
  2021, pp. 789--801.
\newblock \href {https://doi.org/10.1109/HPCA51647.2021.00071}
  {\path{doi:10.1109/HPCA51647.2021.00071}}.

\bibitem{hybridflow}
G.~Sheng, C.~Zhang, Z.~Ye, X.~Wu, W.~Zhang, R.~Zhang, Y.~Peng, H.~Lin, C.~Wu,
  {HybridFlow}: A flexible and efficient {RLHF} framework, in: Proceedings of
  the Twentieth European Conference on Computer Systems, ACM, 2025, pp.
  1279--1297,
  \href{https://i.cs.hku.hk/~cwu/papers/gmsheng-eurosys25.pdf}{Author version}.
\newblock \href {https://doi.org/10.1145/3689031.3696075}
  {\path{doi:10.1145/3689031.3696075}}.

\bibitem{vllm}
W.~Kwon, Z.~Li, S.~Zhuang, Y.~Sheng, L.~Zheng, C.~H. Yu, J.~E. Gonzalez,
  H.~Zhang, I.~Stoica, Efficient memory management for large language model
  serving with {PagedAttention}, in: Proceedings of the 29th Symposium on
  Operating Systems Principles, ACM, 2023, pp. 611--626,
  \href{https://arxiv.org/abs/2309.06180}{Author version}.
\newblock \href {https://doi.org/10.1145/3600006.3613165}
  {\path{doi:10.1145/3600006.3613165}}.

\bibitem{torchfix}
{PyTorch contributors}, Assign rendezvous ranks in natural node-address order,
  PyTorch pull request \#194186,
  \href{https://github.com/pytorch/pytorch/commit/92050d6bbb86a545620ece7f9abbf7b28f5fc2cb}{merged
  commit \texttt{92050d6bb}} (2026).

\bibitem{verlfix}
{verl contributors}, Sort placement groups by numeric {IP} so rank order
  follows node order,
  \href{https://github.com/verl-project/verl/pull/7160}{verl pull request
  \#7160} (2026).

\end{thebibliography}
\endgroup

\clearpage
\appendix
\section{Launch paths and reproduction details}
\label{app:paths}

\begin{table}[tbp]
\centering
\caption{Historical audit of rank-producing paths. For scheduler
and operator rows the ordinal is that layer's output; another
producer may still replace it. KubeRay is excluded because the
inspected worker specification has no rank ordinal.}
\label{tab:paths}
\small
\begin{tabularx}{\linewidth}{@{}p{.32\linewidth}Yp{.17\linewidth}@{}}
\toprule
Path & Assignment site or rule & Mechanism \\
\midrule
\code{torchrun static} & Read configured node rank & Explicit \\
\code{torchrun c10d} & Enumerate participants sorted by address & String \\
\code{torchrun etcd} (legacy) & Allocate the next rendezvous join position & Discovery \\
\code{torchrun etcd-v2} & Same dynamic producer as \code{c10d} & String \\
Kubeflow Trainer v2, torch & Indexed Job annotation to \code{PET\_NODE\_RANK} & Explicit \\
Kubeflow v1, no elastic policy & Parse replica index in the PyTorchJob controller & Integer \\
Kubeflow v1, default elastic policy backend & Select \code{c10d}; downstream participant order wins & String \\
Kubeflow MPI Operator & Write hostfile in replica index order & List \\
DeepSpeed launcher & Enumerate hosts in input hostfile order & List \\
Slurm node ID & Natural name comparison and numeric range expansion & Natural \\
Slurm with node-ranking plugin & Topology plugin controls node ranking & Topology \\
verl, Ray controller & Sort placement-group host IPs as text & String \\
Ray Train TorchTrainer & Group in worker discovery order, then sort local device IDs & Discovery \\
Volcano Job & Parse integer task index & Integer \\
JobSet & Use Indexed Job and integer JobSet index & Integer \\
LeaderWorkerSet & Parse StatefulSet worker ordinal & Integer \\
\bottomrule
\end{tabularx}
\end{table}

The audit used the following repository snapshots: PyTorch
\code{7269437d6557}, Kubeflow Trainer v2 \code{41203354f0f2},
Kubeflow v1 \code{release-1.9} (branch snapshot, not commit-pinned in
the surviving notes), MPI Operator \code{9671778d1a44}, DeepSpeed
\code{da0664072818}, Slurm \code{8ae1f0b74648}, verl
\code{4a2cba76f7f6}, Ray \code{328e6b7646fa}, Volcano
\code{5727cc6241a8}, JobSet \code{39d8ff937db9}, and LeaderWorkerSet
\code{32a9c3792706}. These versions anchor the mechanism counts in
\cref{tab:paths}. At the PyTorch pin, \code{run.py} builds the
rendezvous configuration, \code{registry.py} selects the handler, and
\code{dynamic\_rendezvous.py} enumerates the participants. The
verl pin fixes the sort and rank expansion in
\code{single\_controller/ray/base.py}~\cite{torchaudit,verlsource}.

\begin{table}[tbp]
\centering
\caption{Recorded single-machine tests of the historical PyTorch
path (2.12.1+cpu). For the last four rows, vector entries refer to
\code{node66}, \code{node7}, \code{node70}, and \code{node8} in that
order. An environment reproduction supplies the variables generated
by a Kubeflow controller without deploying that controller.}
\label{tab:desk-tests}
\small
\begin{tabularx}{\linewidth}{@{}p{.10\linewidth}YY@{}}
\toprule
Case & Intervention & Worker result \\
\midrule
E1 & \code{c10d}, mixed widths; start order 7, 66, 8, 70
   & Ranks 0--3 on hosts 66, 7, 70, 8 \\
E2 & \code{c10d}, equal-width zero-padded names
   & Ranks 0--3 on hosts 007, 008, 066, 070 \\
E3 & Explicit ranks \((2,3,0,1)\), \code{c10d}
   & \((0,1,2,3)\) \\
E4 & Same explicit ranks, \code{static}
   & \((2,3,0,1)\) \\
E5 & Same ranks via \code{PET\_NODE\_RANK}, \code{static}
   & \((2,3,0,1)\) \\
E6 & E5 with \code{PET\_RDZV\_BACKEND=c10d}
   & \((0,1,2,3)\) \\
\bottomrule
\end{tabularx}
\end{table}

We found no expected peer-order input in the audited PyTorch launch
paths. The worker
environment reports local rank and group information, not a peer host
manifest for validation. This observation does not preclude extra
checks in application code or enforcement at a scheduler. It also
does not establish the behaviour of paths we did not exercise, such
as the default order of all MPI launchers.

\section{Additional timing data and decisions}
\label{app:measurements}

The original decision rules distinguish an interpretable measurement from
a successful validation of a forecast. \Cref{tab:decisions} records which
criteria the data met, including tests whose outcomes remained descriptive.

\begin{table}[!htbp]
\centering
\caption{Selected original decision rules and observed outcomes.
The descriptive observations remain in the main text when a decision
cannot be made under the original rule.}
\label{tab:decisions}
\small
\begin{tabularx}{\linewidth}{@{}>{\raggedright\arraybackslash}p{.21\linewidth}YY@{}}
\toprule
Question & Rule fixed before the deciding runs & Outcome \\
\midrule
Is crossing count sufficient? & Verify distinct default/blocked geometry; resolve uniform excess at \(\ge 1.5\) s; default excess at least twice uniform excess rejects an \(f\)-only cost description.
& Both meet the thresholds. Pair I has a concurrency annotation; Pair II provides the unflagged contrast. \\
Does the override cost time inside one chassis? & Compare actor-update time against a 2\% threshold.
& All four within-round changes below threshold. Whole-step differences are separate. \\
Is NCCL bandwidth order-sensitive? & Planned placement groups and eight GPUs per node; 5\% positive and below 2\% null thresholds.
& Different allocation shape and proxy-selected arms; descriptive only. \\
Does the selected order slow the FSDP probe? & Sequence-512 minimum ratio \(\ge 1.03\) for positive; all ratios \(<1.015\) for null.
& Middle band, neither decision. \\
Does the joint MATH forecast hold? & Steady saving in 7.3--12.3\% and difference in 36--52 s/step.
& The relative saving meets its band; the absolute difference exceeds its band. \\
\bottomrule
\end{tabularx}
\end{table}

\subsection{Step-level and run-level observations}

\begin{table}[tbp]
\centering
\caption{Pair I seconds by step, before averaging. Each column comes
from one arm on the same node set. The four steps are repeated
observations within an arm.}
\label{tab:steps}
\begin{tabular}{@{}rrrr@{}}
\toprule
Step & Blocked (s) & Uniform (s) & Default (s) \\
\midrule
3 & 153.777 & 160.681 & 177.948 \\
4 & 155.628 & 162.924 & 178.638 \\
5 & 153.335 & 159.732 & 176.511 \\
6 & 157.776 & 162.643 & 177.927 \\
\bottomrule
\end{tabular}

\end{table}

\begin{table}[tbp]
\centering
\caption{Single-chassis control. Time is averaged over steps 2--3
within a round. Differences are relative to blocked in that round.}
\label{tab:intra}
\small
\begin{tabular}{@{}rlrrrr@{}}
\toprule
Round & Order & Actor (s) & Step (s) & Actor $\Delta$ & Step $\Delta$ \\
\midrule
1 & Blocked & 35.541 & 228.399 & -- & -- \\
1 & Interleaved & 35.696 & 232.113 & +0.44\% & +1.63\% \\
1 & Pairs of two & 36.142 & 229.960 & +1.69\% & +0.68\% \\
2 & Blocked & 35.433 & 231.044 & -- & -- \\
2 & Interleaved & 35.642 & 233.458 & +0.59\% & +1.05\% \\
2 & Pairs of two & 35.964 & 230.186 & +1.50\% & -0.37\% \\
\bottomrule
\end{tabular}

\end{table}

\begin{table}[tbp]
\centering
\caption{A800 FSDP timings. Each cell \(b_i\) or \(w_i\) is a median
over steps 3--21 in one round; the two order labels refer to the
pairwise bandwidth proxy, not measured training-time extremes.}
\label{tab:fsdp}
\begin{tabular}{@{}rrrrrrr@{}}
\toprule
Length & $b_1$ (s) & $w_1$ (s) & $b_2$ (s) & $w_2$ (s) & $w_1/b_1$ & $w_2/b_2$ \\
\midrule
4096 & 0.775 & 0.781 & 0.782 & 0.778 & 1.0077 & 0.9949 \\
512 & 0.656 & 0.667 & 0.667 & 0.670 & 1.0168 & 1.0045 \\
\bottomrule
\end{tabular}

\end{table}

The NCCL tests used one A800 per node and InfiniBand on the tested
site (NCCL 2.27.3). The original collective plan called for four
nodes of eight GPUs and an inter-placement-group contrast. The
available allocation used eight of one and exposed no such placement
group control. The selected-order comparison is therefore descriptive.
The separate FSDP timing study used a roughly 1.9B-parameter model and
measured two adjacent \(b,w\) pairs at each length. Its original
thresholds were a minimum sequence-512 ratio at least 1.03 for a
positive result, or all measured ratios below 1.015 for a null.
Neither condition holds. The saved round medians and ratios are in
\cref{tab:fsdp}; \cref{fig:controls} includes the repeat variation.

\begin{table}[tbp]
\centering
\caption{Per-order HCCL medians. For the large messages, the input
buffer is 64 MiB per rank; bandwidth accounting is operation-specific.
All three pair medians use all available observations. The small-message
column is 16 KiB AllGather latency.}
\label{tab:collective-details}
\small
\begin{tabular}{@{}llrrrrr@{}}
\toprule
Pair & Order & Runs & AG (GB/s) & AR (GB/s) & A2A (GB/s) & Small (ms) \\
\midrule
C1 & Blocked & 3 & 100.5 & 110.1 & 18.4 & 3.892 \\
C1 & Interleaved & 3 & 47.5 & 58.7 & 11.5 & 3.737 \\
C2 & Blocked & 3 & 97.9 & 119.1 & 15.1 & 3.649 \\
C2 & Interleaved & 3 & 54.8 & 61.7 & 9.6 & 3.898 \\
C3 & Blocked & 3 & 98.3 & 116.0 & 15.1 & 3.936 \\
C3 & Interleaved & 2 & 50.2 & 58.6 & 9.7 & 4.060 \\
\bottomrule
\end{tabular}

\end{table}

In \cref{tab:collective-details}, the measured AllGather rate is the
delivered volume over time, AllReduce uses bus-equivalent bandwidth, and
AllToAll uses egress volume over time. Two low measurements in the
blocked condition remain in the data. Their cause is unknown. One
planned interleaved run on C3 has no usable output. The reported
median for that arm is the midpoint of its two successful values.
The small-message observations do not rule out bandwidth bottlenecks
at larger message sizes.

\subsection{Synthetic exposure calibration}

\begin{figure}[tbp]
\centering
\includegraphics[width=\linewidth]{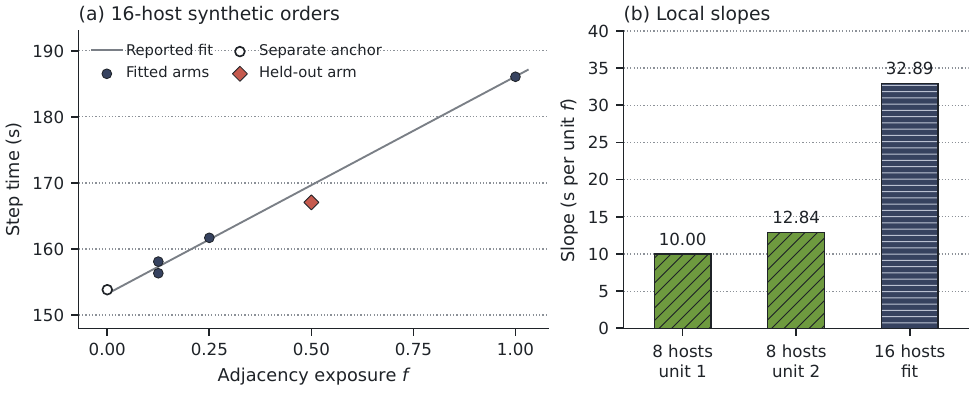}
\caption{Historical calibration for uniformly spaced synthetic
orderings. Left: observed 16-host mean times and the originally
reported fit. The single-chassis anchor and held-out \(f=0.5\) point
were not used to fit the line. Right: the fitted slopes of the two
8-host units and the 16-host calibration. These are estimates within
tested designs, not a scaling curve.}
\label{fig:calibration}
\end{figure}

Within one uniformly spaced family, the 16-host campaign reported
\(153.22+32.89f\) seconds, fitted on \(f\in\{0.125,0.25,1\}\) with
two observations at \(0.125\). Its held-out \(f=0.50\) point measured
167.06 seconds, versus a 169.67-second forecast, inside the historical
5\% tolerance. This is one holdout, not validation of linearity.
The same-\(f\) counterexample in \cref{fig:ordering} shows why the
fit should not be applied to the real default. The two 8-host fits
had slopes of 10.00 and 12.84 seconds per unit \(f\), against 32.89
for the 16-host calibration. This is evidence against applying a
fixed slope across the measured setups, not evidence of a scale trend
(\cref{fig:calibration}).

\subsection{Refit sensitivity and non-GRPO probes}

\begin{table}[tbp]
\centering
\caption{Factorial cell means (s/step). Two cells have distinct
values with or without one annotated epoch. The timing of the
exclusion decision relative to outcome inspection is not recoverable;
both versions are shown.}
\label{tab:factor}
\begin{tabular}{@{}llrr@{}}
\toprule
Order & Bucketed refit & All epochs (s) & Annotated epochs omitted (s) \\
\midrule
Historical default & Off & 272.82 & 267.38 \\
Historical default & On & 254.90 & 254.90 \\
Blocked & Off & 246.60 & 246.60 \\
Blocked & On & 242.91 & 233.21 \\
\bottomrule
\end{tabular}

\end{table}

The factorial data contain five epochs per cell before exclusions.
In the two affected cells one epoch is removed in the annotated
summary. These are local contrasts at a heavier batch setting than
the three-arm comparison; ratios in different rows do not add.
For the whole-job results, the fixed-arm drift criterion was missed
on one immune pair; an earlier sequence also failed the criterion
and is not part of \cref{tab:jobs}. For MATH, the measured
steady-state saving, 11.94\%, met its forecast interval, but the
observed 54.96 s/step difference exceeded the specified 36--52 s
band. The joint forecast therefore did not pass, even though both
jobs completed and the direction of the saving was positive.

\begin{table}[tbp]
\centering
\caption{Additional fixed-allocation timing probes. The comparison
order is fully interleaved and the denominator is blocked. These
archived summaries are not pooled with the historical-default
GRPO measurements.}
\label{tab:workload-probes}
\small
\begin{tabularx}{\linewidth}{@{}p{.30\linewidth}YY@{}}
\toprule
Workload & Readout & Scope \\
\midrule
Dense FSDP pretraining probe & 0.7859 vs.\ 0.8389 s/step
& One Ascend allocation, 1.9B parameters; two runs of each order \\
Alpaca supervised fine-tuning probe & Interleaved/blocked ratios
1.398, 1.387, 1.361 & Three adjacent pairs on one allocation, not
three independent fabrics \\
DeepSeek-V2-Lite GRPO probe & 732.50 vs.\ 751.76 s/step
& One 8-host pair; ratio 1.0263 fell in the report-only band \\
\bottomrule
\end{tabularx}
\end{table}

\Cref{tab:workload-probes} retains other workload shapes from the
campaign. They show what different communication and computation
mixes can produce. The short FSDP probes and the different-model GRPO
run do not establish a common effect size across training regimes.

\subsection{Repeated contrasts with forced interleaving}

\begin{figure}[tbp]
\centering
\includegraphics[width=\linewidth]{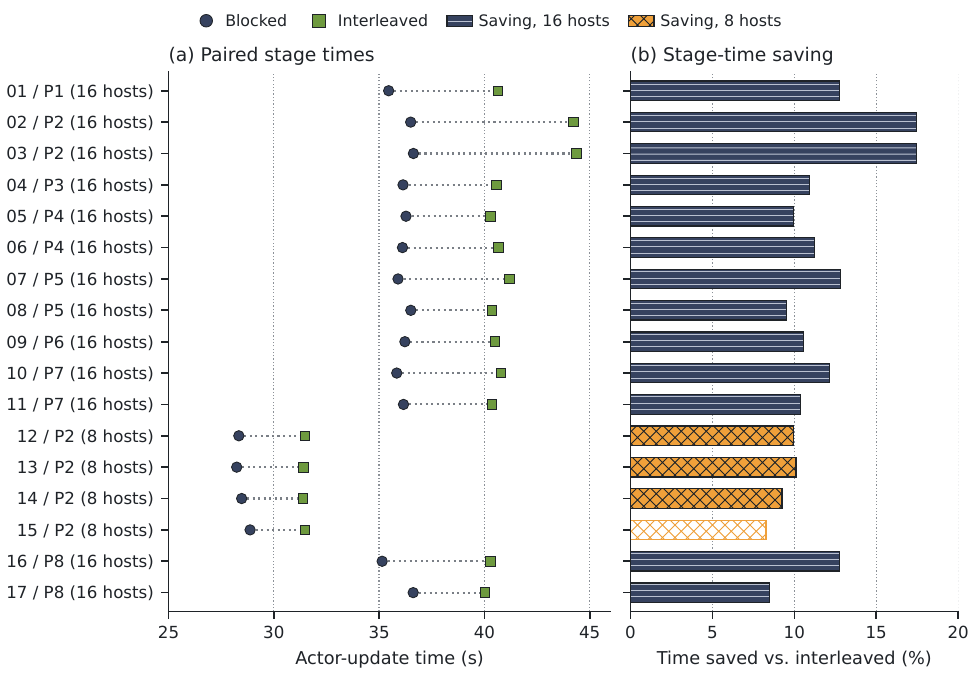}
\caption{Seventeen geometry-verified blocked versus forced-interleaved
actor-stage comparisons. Labels give suite number, repeating chassis-pair
identifier and node count. The hollow bar in (b) marks the suite timed
from step 2 only after a transient affected both arms' step 3. Savings
use the interleaved actor time as the denominator. The measurements
are not historical-default or whole-step contrasts.}
\label{fig:actor-pairs}
\end{figure}

\Cref{fig:actor-pairs} shows the complete set of geometry-verified
paired actor-stage measurements in the retained ordering matrix.
Blocked is faster in each set, with stage-time savings of
8.3--17.5\%. The design includes repeated and counterbalanced
suites on the same chassis pairs and two allocation sizes. The plot
keeps the individual comparisons visible without treating them as
17 independent estimates of the primary whole-step effect. Two
historical default timings without runtime geometry and other
unusable arms are not members of this forced-order comparison.

\subsection{Quality checks paired with the timing comparisons}
\label{sec:quality}

\begin{table}[tbp]
\centering
\caption{End-of-run validation in the matched whole-job comparisons.
The signed difference is changed minus historical in percentage points
(pp). A dash means the companion record retains only the absolute
difference, not both endpoints. The historical acceptance threshold
was an absolute difference of at most 1 pp.}
\label{tab:quality}
\begin{tabular}{@{}lrrrr@{}}
\toprule
Job pair & Historical & Changed & Signed (pp) & Absolute (pp) \\
\midrule
GSM8K, exposed 1 & 0.9318 & 0.9280 & -0.38 & 0.38 \\
GSM8K, exposed 2 & -- & -- & -- & 0.30 \\
GSM8K, immune 1 & 0.9340 & 0.9431 & +0.91 & 0.91 \\
GSM8K, immune 2 & -- & -- & -- & 0.08 \\
MATH, exposed & 0.7713 & 0.7715 & +0.02 & 0.02 \\
\bottomrule
\end{tabular}

\end{table}

\begin{figure}[tbp]
\centering
\includegraphics[width=\linewidth]{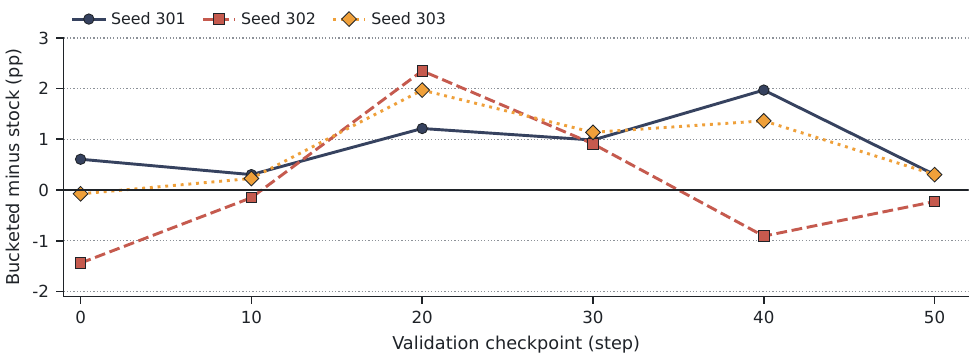}
\caption{Paired score differences at the saved validation checkpoints
of a separate, refit-only study. Three seeds each completed 58 training
steps; step 50 was the last logged validation. Positive means higher
score with bucketed refit. These are checkpoint aggregates, not
paired scores for individual completions.}
\label{fig:quality}
\end{figure}

The whole-job results have paired validation summaries
(\cref{tab:quality}). The known endpoint differences are not all
positive. The changed arm drops by 0.38 pp on one exposed GSM8K
pair and increases by 0.02 pp on MATH. The annotated immune timing
pair passes the score criterion; this does not repair its timing
drift. No matching of individual sampled completions is available.

In the separate refit-only study, last-checkpoint differences for
the three same-seed pairs are \(+0.30\), \(-0.23\) and \(+0.30\) pp.
They differ at earlier checkpoints by up to 2.35 pp in absolute terms
(\cref{fig:quality}), so the original prediction of identical
validation trajectories does not hold. The reported exact
weight-reconstruction check covers tensor transfer, not identical
stochastic rollouts. Neither this control nor the aggregate end
points establishes sample-level equivalence or a quality advantage
for reordering.

\section{Membership change and slot replacement}
\label{app:elastic}

A dynamic backend can recompute the effective mapping when membership
changes. In the saved CPU reproduction, three participants of a
\(3{:}4\) launch first received ranks 0, 1 and 2 on \code{node12},
\code{node2} and \code{node3}. Adding \code{node11} at the start of
the historical name order renumbered all three incumbents. This is
one construction, not a general survival fraction. In particular,
re-enumerating an originally sorted map preserves the prefix before a
removed entry. A \(1/N\) expectation for \(N\) slots would require a
uniform independently permuted reference, not merely a reference
order different from the sort. PyTorch documents that worker ranks
need not be stable across restarts~\cite{torchdocs}.

\subsection{Replacement mechanism}

The RankGuard rendezvous prototype separates membership discovery from
slot assignment. It uses the backend's current membership, reads
the previous host-to-slot map, and retains slots whose hosts are still
present and whose slot numbers fit the new world. On a same-size
replacement it fills vacant slots; a configured domain order can
order the initial map and the unassigned candidates. On shrink,
surviving slots beyond the new range must move. Agents compare the
round's mapping through the store and derive the worker bootstrap
coordinator from the assigned rank-zero host. Turning persistence
off recomputes a mapping from the current membership. This is a
control for reusing the old map within the prototype, not a
reproduction of another training runtime. The handler returns the
stock assignment if its participant snapshot disagrees with the
backend result. If agents submit different candidate maps for the
same round, the handler rejects a map that disagrees with the one
recorded in the store. Both checks depend on the live rendezvous
store; they do not provide state replication or recovery after
loss of that store.

\begin{figure}[tbp]
\centering
\includegraphics[width=\linewidth]{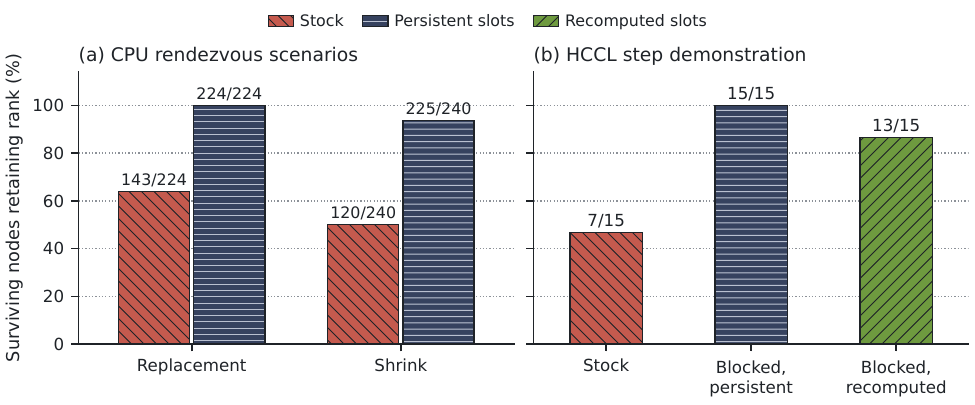}
\caption{Observed survivor node-rank retention. Left: 16 scenarios
per event and policy in the CPU rendezvous exercise. Right: one
replacement event per arm with HCCL training steps. Counts are
preserved nodes over surviving nodes. The two panels use different
protocols and must not be pooled.}
\label{fig:elastic}
\end{figure}

\begin{table}[tbp]
\centering
\caption{Completed CPU rendezvous scenarios and median time to the
new rendezvous. The unit is the entire replacement or shrink
scenario, not an independent trial per rank.}
\label{tab:churn}
\begin{tabular}{@{}llrrr@{}}
\toprule
Event & Policy & Scenarios & Retained & Median (s) \\
\midrule
Replace & Stock & 16 & 143/224 & 2.34 \\
Replace & Persistent & 16 & 224/224 & 2.31 \\
Shrink & Stock & 16 & 120/240 & 7.48 \\
Shrink & Persistent & 16 & 225/240 & 7.65 \\
\bottomrule
\end{tabular}

\end{table}

The complete artifact records 64 successful CPU rendezvous scenarios
with the stock historical backend and the prototype
(\cref{tab:churn}). Replacements start and end with 15 participants;
shrink begins with 16 and ends with 15. Retention under the persistent
policy is 224/224 and 225/240, respectively. All 32 prototype scenarios
record agreement on the same map. The observed shrink median is
about 0.17 s higher than stock and exceeds the pre-specified 0.10 s
added-latency criterion. Resume-time savings cannot be inferred
from that median or from the small replacement-median difference.

\subsection{A training-step demonstration}

\begin{table}[tbp]
\centering
\caption{Three HCCL arms with one injected replacement each.
Pre/post values are observed median step times (s), not
interruption latency. Restored training state was not tested.}
\label{tab:elastic-live}
\small
\begin{tabular}{@{}lrrrr@{}}
\toprule
Policy & Retained & Pre (s) & Post (s) & Regrouped \\
\midrule
Stock & 7/15 & 0.03823 & 0.03731 & Yes \\
Blocked, persistent & 15/15 & 0.03433 & 0.03459 & Yes \\
Blocked, recomputed & 13/15 & 0.03413 & 0.03481 & Yes \\
\bottomrule
\end{tabular}

\end{table}

The HCCL run kills one host's agent in a fixed-size 16-host job and
admits a spare from the same chassis. A small replicated model
executes forward, backward, AdamW and gradient all-reduce steps
before and after the new process group is formed. All three arms
record post-event steps on the expected hosts. The stock backend
retains 7 of 15 surviving node ranks, the prototype with persistence
retains 15, and the prototype without persistence retains 13
(\cref{fig:elastic,tab:elastic-live}). These are single-event observations.
The worker initializes a new model and optimizer after restart.
It does not restore checkpointed parameters, optimizer state, or
progress. In particular, execution after regrouping is not evidence
of resuming the interrupted trajectory, zero downtime, or a
lower time to equivalent training progress.

\subsection{Comparison with existing rank policies}
\label{sec:elastic-comparison}

The archived policy test executes NVRx's \code{FillGaps} on the
same one-member-removal inputs as RankGuard. Across all 527
failure positions in worlds of size 2 through 32, the two produce
identical maps for the healthy participants. In two separate
\code{Tree} fixtures with pre-initialized reserves, NVRx retains
7/7 healthy active ranks. It uses a local reserve when available
and a reserve from another domain when upward search is permitted
and no local reserve is available~\cite{nvrx}. These cases establish
that slot retention is already available under the tested NVRx
assumptions.

DLRover carries a logical slot in replacement metadata and can
derive worker order from the current topology~\cite{dlrover}. In
the archived comparison, its \code{ep\_dp\_pp} sorter receives the same
two-domain layout and membership event as RankGuard; the fixture
supplies the inherited logical slot. Replacing each of the eight
hosts in its original domain gives the same map under both
policies. After a cross-domain replacement the policies can
disagree: retaining more ranks can also produce more crossing
adjacencies (\cref{tab:policy-cases}). Both outcomes are meaningful;
the exposure proxy cannot tell which would train faster.

\begin{table}[tbp]
\centering
\small
\caption{Archived policy comparison against the DLRover sorter
(DLR); RG denotes RankGuard. Retention is the fraction of surviving
node ranks that keep their number. Exposure is the host-adjacency
fraction \(f\); it is not a timing result. The same-domain row is one
representative slot of eight tested.}
\label{tab:policy-cases}
\begin{tabular}{@{}lrrrr@{}}
\toprule
Event & RG retained & DLR retained & RG exposure & DLR exposure \\
\midrule
Same-domain replacement & 7/7 & 7/7 & 1/4 & 1/4 \\
Cross-domain replacement & 7/7 & 5/7 & 1/2 & 1/4 \\
Shrink & 6/7 & 1/7 & 4/7 & 2/7 \\
Grow & 8/8 & 4/8 & 2/9 & 2/9 \\
\bottomrule
\end{tabular}

\end{table}

The implementations used here are pinned to NVRx
\code{49af0b03f145} and DLRover \code{e35b1ad90e29}. The archived
harness runs the upstream policy definitions with local fixtures
in place of runtime scaffolding. It does not run their failure
detectors, orchestrators, accelerator workers or checkpoint
paths. In particular, the nonpersistent arm of the HCCL
demonstration is not a DLRover or NVRx baseline.

\section{Naming discordance in public host lists}
\label{app:survey}

\begin{figure}[!htbp]
\centering
\includegraphics[width=\linewidth]{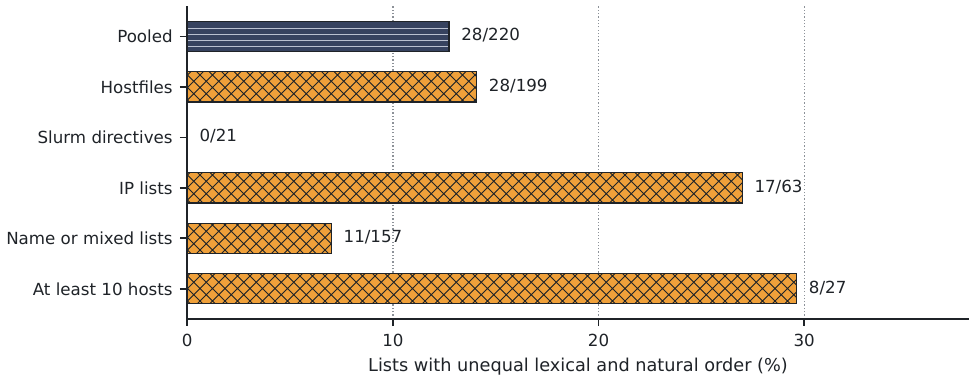}
\caption{Public host lists with different lexical and natural
orders. Denominators count distinct classified lists, not physical
sites. Subsets overlap. Labels are counts, not estimates of the number
of jobs affected.}
\label{fig:survey}
\end{figure}

Five pre-specified GitHub code-search queries in September 2026
returned 1,441 hits and 1,147 unique records. Of 839 parsed lists,
468 had fewer than two hosts after filtering, 16 had no numeric
ordinal, and 135 were duplicate host lists. The 220 classified
lists came from 179 repositories. For each such list the survey
compared the sequence of host identities produced by string and
natural keys. The sequences differ for 28 of 220 lists
(\cref{fig:survey,tab:survey}). Of the other 192, 125 have equally
wide unpadded fields in that particular list. A later allocation
with different widths could change their classification.

The denominator includes MPI or DeepSpeed-style hostfiles and
Slurm directives, examples as well as non-template files. A
launcher that respects file order need not exhibit a permutation
when its file contains mixed widths. The survey establishes the
availability of names on which the comparison rule matters; it
does not identify which consumer will read a list, map it onto a
physical tier, or produce a slowdown. Repository-level summaries
have the same selection boundary.

\begin{table}[!htbp]
\centering
\caption{Counts of classified public host lists with distinct
lexical and natural orders. Subsets overlap and are descriptive.}
\label{tab:survey}
\begin{tabular}{@{}lrrr@{}}
\toprule
Stratum & Discordant & Lists & Fraction \\
\midrule
Pooled & 28 & 220 & 12.7\% \\
Hostfiles & 28 & 199 & 14.1\% \\
Slurm directives & 0 & 21 & 0.0\% \\
IP lists & 17 & 63 & 27.0\% \\
Name or mixed lists & 11 & 157 & 7.0\% \\
At least 10 hosts & 8 & 27 & 29.6\% \\
\bottomrule
\end{tabular}

\end{table}

\section{Figure and table data}
\label{app:artifact}

The companion figure package contains machine-readable observations
and a renderer. It regenerates vector figures and the data tables from
CPU-readable inputs, without a cluster, model weights or network
access. The LaTeX package is separate and already includes the figure
PDFs and table inputs needed to compile the report. Its tables
distinguish step-level extracts from run-level summaries and record
the units used for each comparison.

\begin{table}[!htbp]
\centering
\caption{Traceability of the principal measurements in the companion
data. The terms in the right column describe what is retained for
replotting, not the completeness of the original runtime artifacts.}
\label{tab:traceability}
\small
\begin{tabularx}{\linewidth}{@{}p{.30\linewidth}YY@{}}
\toprule
Topic & Display & Retained inputs \\
\midrule
Overview & \cref{fig:overview} & None; schematic of the audited layers \\
Backend comparison & \cref{fig:overwrite} & Relabelled per-host requested and delivered ranks \\
Cross-chassis training & \cref{fig:ordering,tab:ordering,tab:steps} & Step extracts for Pair I; archived means for Pair II \\
Boundary comparisons & \cref{fig:controls,tab:intra,tab:fsdp} & Two within-chassis rounds; NCCL per-round rates and FSDP steps \\
Collective sensitivity & \cref{fig:collectives,tab:collective-details} & Successful runs and a failed-run indicator \\
Refit and job wall time & \cref{fig:factor,fig:jobs,tab:jobs,tab:factor} & Factorial cell means; four matched step arrays for both windows and one archived pair summary \\
Group membership and exposure & \cref{fig:groups,fig:calibration,fig:survey} & Logical group labels, recorded step extracts and survey totals \\
Repeated forced orders & \cref{fig:actor-pairs} & Paired actor-stage figures with repeating pair identifiers \\
Validation & \cref{fig:quality,tab:quality} & Three refit-only seed pairs, whole-job score differences and available endpoints \\
Membership changes & \cref{fig:elastic,tab:churn,tab:elastic-live} & Per-policy scenario summaries and three event summaries \\
Upstream policy fixtures & \cref{tab:policy-cases} & Pinned revisions and archived assignment summaries; no runtime timings \\
\bottomrule
\end{tabularx}
\end{table}

The package supports figure regeneration and numerical checks from
recorded observations. It is not a self-contained rerun of the
accelerator experiments. Some historic values are available only
as contemporaneous aggregates; the report does not substitute
synthetic per-step values for those aggregates.

\end{document}